\documentclass[]{pasj02} 
\usepackage[switch,mathlines]{lineno}
\usepackage[authoryear, round]{natbib}
\usepackage{physics}
\usepackage{url}
\usepackage{comment}

\jyear{2026}
\Received{}
\Accepted{}

\begin{document}

\title{Modeling scattered and thermal emission light curves of exoplanets with Saturn-like rings: Implications for direct-imaging detection}

\author{
 Toshi \textsc{Suganuma},
 \altaffilmark{1}\altemailmark
 \orcid{0009-0007-2926-1924}
 \email{suganuma-toshi548@g.ecc.u-tokyo.ac.jp}
 Yuka \textsc{Fujii},
 \altaffilmark{2,3,4}
 \orcid{0000-0002-2786-0786}
 and
 Taichi \textsc{Uyama}
 \altaffilmark{5,6}
 \orcid{0000-0002-6879-3030}
}
\altaffiltext{1}{Department of Multi-Disciplinary Sciences, Graduate School of Arts and Sciences, The University of Tokyo, 3-8-1 Komaba, Meguro, Tokyo 153-8902, Japan}
\altaffiltext{2}{Division of Science, National Astronomical Observatory of Japan, 2-21-1 Osawa, Mitaka, Tokyo 181-8588, Japan}
\altaffiltext{3}{Graduate Institute for Advanced Studies, SOKENDAI, 2-21-1 Osawa, Mitaka, Tokyo 181-8588, Japan}
\altaffiltext{4}{Department of Earth and Planetary Science, University of Tokyo, 7-3-1 Hongo, Bunkyo-ku, Tokyo 113-0033, Japan}
\altaffiltext{5}{Astrobiology Center, 2-21-1 Osawa, Mitaka, Tokyo 181-8588, Japan}
\altaffiltext{6}{Subaru Telescope, National Astronomical Observatory of Japan, 2-21-1 Osawa, Mitaka, Tokyo 181-8588, Japan}


\maketitle

\begin{abstract}
Despite the ubiquity of planetary rings in the Solar System, robust detections of exoplanetary rings (exorings) remain elusive. Direct-imaging facilities, such as the recently launched Nancy Grace Roman Space Telescope (Roman), the Habitable Worlds Observatory (HWO), and future mid-infrared space missions like the Large Interferometer For Exoplanets (LIFE), offer an opportunity to discover and characterize exorings across optical to thermal infrared wavelengths. We develop a semi-analytical framework that models, within a common geometry, both the scattered light and thermal emission light curves of exoplanets with Saturn-like rings. 
The scattered light model treats the ring particles as Lambert spheres and includes their mutual shadowing, while the infrared thermal emission model accounts for radiative heating from both the host star and the planet. 
We find that the ring contribution to the total flux is larger in thermal emission than in scattered light for mature, temperate giant planets with rocky ring particles in most cases. 
Using the modeled light curves, we evaluate two diagnostics to infer the presence of exorings: the asymmetry between the two quadrature phases, and a $\chi^2$ test against the best-fit ringless model with ten observational epochs. 
For broadly distributed spin axes, the detection probabilities depend only weakly on orbital inclination, except for full-orbit sampling in scattered light, for which they increase toward edge-on orbits. When spin--orbit alignment is favored, they decrease toward edge-on orbits because of the smaller projected ring area, except for full-orbit sampling in scattered light, for which the decrease is compensated by the stronger scattering by the ring particles at the small phase angles reached only in inclined orbits. 
These models aid in interpreting direct-imaging observations and assessing the detectability of exorings.
\end{abstract}

\section{Introduction}

In our Solar System, all four giant planets are currently known to possess ring systems, with Saturn's prominent rings having been known for centuries. 
Recent discoveries of rings around small Solar System bodies (Chariklo, \citealt{Braga2014}; Quaoar, \citealt{Morgado2023}) further suggest that ring systems are not unique to giant planets but may be widespread among planetary bodies. 
Theoretical studies suggest that massive, optically thick rings---analogous to Saturn's main rings rather than tenuous dust rings---can naturally form around giant exoplanets through processes such as the tidal disruption of a large body passing close to the planet \citep[e.g.,][]{Hyodo2017}.
If such ring systems are indeed common, their detection around extrasolar planets (hereafter exorings) would provide a unique window into the formation and evolution of satellites. 

Exorings have so far been searched for mainly through transits. 
Ringed planets are predicted to produce anomalies in transit light curves \citep{Barnes2004}, in the Rossiter-McLaughlin effect \citep{Ohta2009}, and in transmission spectra \citep{Ohno2022}. 
However, systematic searches in Kepler data have yielded only upper limits on their occurrence \citep[e.g.,][]{Heising2015, Aizawa2018}. 
A likely reason is that transiting planets are strongly biased toward close-in orbits, whereas rings large enough to be detectable may only be present at larger distances from the host star. 
Stable rings may even be restricted to regions sufficiently far from the host star, where ring particles can remain icy and mechanically weak \citep{Hedman2015}. 
This motivates future searches targeting planets on wider orbits. 
An intriguing case is the complex, weeks-long dimming event observed in the J1407 system, which has been interpreted as a transit of a giant ring system with an orbital period of at least $\sim 850$~days \citep[e.g.,][]{Mamajek2012, Kenworthy2015}, although a recent ALMA non-detection challenges the interpretations involving a dusty ring-bearing object \citep{Klaassen+2025}.

Direct-imaging represents a promising alternative avenue for exoring detection. 
Saturn-like major exorings are expected to have first-order effects on the scattered and thermal emission light curves of the planetary signals, altering the total observed brightness and its orbital phase variations. 
Studying these effects is particularly motivated by the ongoing development of direct-imaging facilities. 
Coronagraphic observations with the James Webb Space Telescope (JWST) have broadened the range of planets accessible through direct-imaging, while the Nancy Grace Roman Space Telescope (Roman) will soon observe scattered light from Jupiter-like planets at a few au from nearby Sun-like stars \citep{Wolff+2026}. 
Extremely Large Telescopes (ELTs), the Habitable Worlds Observatory (HWO), and the proposed Large Interferometer For Exoplanets mission concept \citep[LIFE;][]{LIFE} will be sensitive to scattered light or thermal emission from cooler and smaller planets. 
\citet{Rubin2025} investigated the detectability of exorings using JWST/NIRCam through their scattered light and suggested that, under favorable assumptions, ring systems about three times larger than Saturn's could be detectable around the nearest stars. 
While this manuscript was in preparation, three related studies of ringed exoplanets in scattered light also appeared. 
\citet{Lane2026} showed, using the ring model of \citet{Arnold2004} without mutual shadowing (discussed below), that a hypothetical Saturn-like ring system around $\epsilon$ Eridani b could be detectable with the Roman Coronagraph Instrument (CGI); 
\citet{Hasler2026} modeled the reflectance spectra and light curves of a ringed planet based on the empirical reflectance spectra of Jupiter and Saturn's ring, and suggested that ring-induced brightness enhancements and changes in apparent colors could help distinguish ringed planets from ringless planets through multi-band photometry with Roman CGI; \citet{Hopper2026} showed that reflected light from Saturn-like rings could be detectable with HWO around stars as distant as 100~pc under favorable conditions. 
These studies have highlighted the potential of direct-imaging observations for detecting exorings. However, some of these studies assume specific ring geometries or optical depths, while others simplify the scattering properties of the ring particles, for example by assuming isotropic scattering or by adopting empirical reflectance spectra. Flexible and physically consistent models that account for both ring geometry and scattering properties are essential for assessing the detectability of exorings with future instruments, as well as for interpreting observational data when they become available. 

In modeling the scattered light curves of ringed planets, there has been a trade-off between physical realism and computational cost. 
In a pioneering study, \citet{Arnold2004} modeled the light curves of a ringed planet, accounting for single scattering by ring particles as well as mutual shadowing between the planet and the ring, and demonstrated that rings can substantially enhance the planetary brightness and produce characteristic light curves with four extrema. 
Their model assumed isotropic scattering by ring particles, an assumption that is generally unrealistic for particles much larger than the observing wavelength, as is the case for particles in Saturn’s main rings \citep{Zebker1985,Jerousek2020}.
More recently, \citet{Zuluaga2022} developed a general numerical framework that also accounts for transits and secondary eclipses but approximates rings as Lambertian flat plates, an approximation that does not adequately capture scattering by sparsely distributed particles.
In contrast to these simplified scattering treatments, \citet{Dyudina2005} modeled the light curves of ringed planets using a ray-tracing method incorporating empirical scattering properties derived from Pioneer and Voyager photometric observations.
More sophisticated radiative transfer models that also account for polarization have been developed, although they have focused on micron-sized dust particles \citep{Lietzow2023,Veenstra2025}.
Such detailed models, however, are computationally expensive for exploring a broad parameter space. 

In the thermal infrared domain, fewer studies have specifically modeled the light curves of ringed planets, and most of them focus on the Saturnian rings. 
\citet{Froidevaux1981} built thermal models of the Saturnian rings using a simplified single-layer approximation with equidistant particles, accounting for heating sources including the Sun, Saturn, and surrounding particles. 
Subsequent studies by \citet{Ferrari2005} and \citet{Ferrari2006} refined this approach by incorporating specific properties of ring particles such as thermal inertia and spin rotation. 
In addition, \citet{Morishima2011} developed a more sophisticated multi-layer model that includes vertical heat transport, achieving agreement with thermal infrared observations obtained by the Cassini/CIRS. 
These models describe spatially resolved rings in detail, with parameters constrained by observations, whereas for exorings only the disk-integrated flux is observable and the particle properties are unconstrained. What is needed is therefore a model that captures, with a few parameters and at a low computational cost, the dependence of the ring temperature on the stellar incidence angle and the temperature difference between the illuminated and unilluminated faces of the ring, which determine the orbital variation of the disk-integrated flux.

Motivated by the lack of physically grounded yet analytically tractable models, we construct a semi-analytical framework that computes both the scattered light and the thermal emission of ringed planets within a common geometry. 
Using this framework, we investigate the effects of individual model parameters on the light curves and quantify how likely a ring is to be distinguished from a ringless planet as a function of the orbital inclination and the observing strategy. 
We highlight the dependence on inclination because it is likely to be constrained before detailed characterization of a system and could thus be used to prioritize targets. Our study is thus complementary to the studies introduced above and provides a quantitative basis for recognizing rings from phase curves, as called for by \citet{Hopper2026}. 

The organization of this paper is as follows. 
In section~\ref{sec:model}, we construct a model to calculate the visible scattered light and infrared thermal emission from ringed planets and define the diagnostics for ring detection. In section~\ref{sec:results}, we present the model light curves and the resulting ring detectability. In section~\ref{sec:discussion}, we discuss their implications for observational strategies and parameter estimation, as well as the limitations of our model. We summarize our conclusions in section~\ref{sec:summary}.

\section{Light curve modeling}
\label{sec:model}

\subsection{System configuration}
\label{sec:sys_config}

To investigate the light curve characteristics of exoplanets with rings, we develop a semi-analytical model to calculate the light curves of a ringed planet for both scattered light and thermal emission over a full orbit.
We adopt several simplifying assumptions for numerical tractability, as follows. 
A planet is modeled as a sphere; while Jovian planets are likely to exhibit non-negligible oblateness, planetary oblateness has a minimal effect on the light curve \citep{Dyudina2005}. 
We assume a single, spatially uniform, geometrically thin ring in the equatorial plane extending from $1.24\,R_{\mathrm{p}}$ to $2.27\,R_{\mathrm{p}}$, where $R_{\mathrm{p}}$ is the planetary radius, based on the extent of the three major rings of Saturn (A, B, and C rings, \citealt{French2017}). We do not vary the radial extent or location of the ring in this study. While these parameters affect the magnitude of the ring contribution, we expect that they do not qualitatively alter the characteristic features in the light curves. 
We fix the visible Bond albedo of the planet at $a_{\mathrm{p}}=0.3$. 
The visible Bond albedo of the ring particles and the optical depth along the ring normal are denoted by $a_{\mathrm{r}}$ and $\tau $, respectively. 
In our nominal models, we adopt \(a_{\mathrm{r}}=0.1\)  and \(\tau=1\), but we also explore other values of these parameters. The low albedo represents rocky (not icy) ring particles \citep{Schlichting2011}, as expected for our fiducial planet orbiting a Sun-like star at 1~au (section~\ref{sec:key_therm}), where water ice is not expected to be stable. Icy rings with higher albedos, which may be relevant for the giant planets at a few au targeted by Roman, are covered by the dependence on $a_{\mathrm{r}}$ (section~\ref{sec:albedo}). 
The ring albedo in the thermal infrared domain is set to zero. 

\begin{figure}[h]
\begin{center}
\includegraphics[width=0.99\columnwidth]{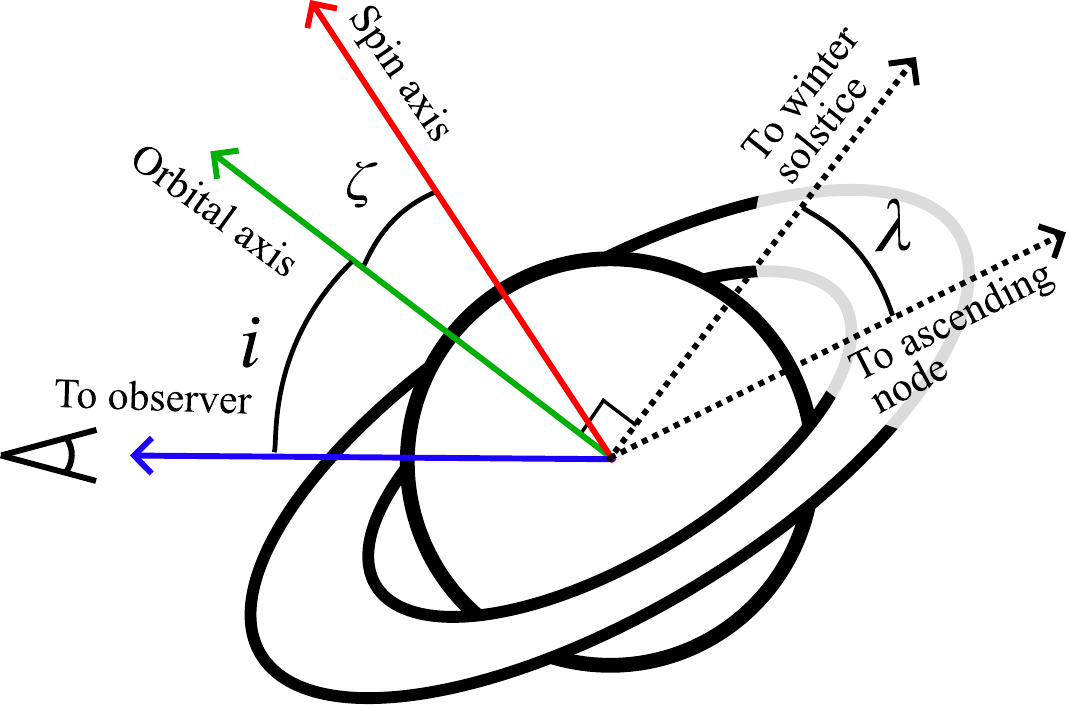}
\end{center}
\caption{Definition of angles specifying the geometry of a ringed planet. The red, green, and blue lines denote the planet's spin axis, orbital normal, and line of sight to the observer, respectively. The obliquity $\zeta$, defined as the angle between the spin axis and the orbital normal, ranges from $0^\circ$ to $90^\circ$. Similarly, the inclination $i$, defined as the angle between the orbital normal and the line of sight, spans $0^\circ$ to $90^\circ$. The two dotted lines indicate the directions of the ascending node and the winter solstice. The spin azimuth $\lambda$, ranging from $0^\circ$ to $360^\circ$, is defined as the angle measured counterclockwise from the ascending node to the projection of the northward-pointing spin axis onto the orbital plane (see the main text).
}
\label{fig:param}
\end{figure}

Our geometric configuration is illustrated in figure~\ref{fig:param}. We define the inclination $i$ as the angle between the orbit normal and the line of sight. Thus, $i=0^\circ\ \mathrm{and}\ 90^\circ$ correspond to face-on and edge-on orbits, as seen by the observer, respectively. The ascending node is defined as the point where the planet crosses the sky plane while moving toward the observer. Planetary obliquity, $\zeta$, is the angle between the orbit normal and the spin axis. 
We define the north pole as the spin pole that lies on the same side of the orbital plane as the orbital angular momentum vector. The spin azimuthal angle, \(\lambda\), is measured counterclockwise from the ascending node to the projection of the northward-pointing spin axis onto the orbital plane, as viewed from the positive side of the orbital normal. 
We introduce the orbital longitude, $\varphi$, to describe the planet's position, defined such that $\varphi = 0^\circ$ at the superior conjunction (i.e., the point where the planet is farthest from the observer and the largest illuminated area is visible) and increases in the direction of the orbital motion. 
The northern winter solstice (i.e., the orbital position where \(\mu_0=-\sin\zeta\); equation~(\ref{eq:mu0})) thus occurs at \(\varphi=\lambda+90^\circ\), so that \(\lambda\) is also the angle from the ascending node to the planet's position at the northern winter solstice. 
We do not distinguish between prograde and retrograde rotation and thus restrict $\zeta $ to the range of $0^{\circ }$--$90^{\circ }$. 
We assume a circular planetary orbit in our calculations. 
Although not explored in this study, the effect of orbital eccentricity can be approximately incorporated into our model by adjusting the incident stellar flux, assuming that the planetary albedo remains constant. 

To calculate the total flux, we discretize the surfaces of both the planet and the ring into a sufficiently large number of grid cells and compute the light from each cell. 
The total flux is obtained by summing the flux contributions from all grid cells that are visible to the observer. 
For the results presented in this work, we set the spatial resolution of the grid to 1/100 of the planetary radius. We have verified that employing a finer grid resolution yields negligible differences in the computed flux, ensuring numerical convergence.
Finally, by repeating the total-flux calculation across a full range of the orbital longitude (from $-180^\circ$ to $180^\circ$), we construct the scattered or thermal emission light curves of the system.

In the following two subsections, we describe how to compute the radiance from each cell.

\subsection{Scattered light model}
\label{sec:scat}

The planet is modeled as a uniform sphere of a Lambertian surface with a constant albedo following \citet{Arnold2004} and \citet{Zuluaga2022}. 
The radiance $I_{\mathrm{p}}$ scattered from a point on the planetary surface can therefore be written as
\begin{equation}
I_{\mathrm{p}} = \frac{F_1 \mu_{0,\mathrm p} a_{\mathrm p}}{\pi}, \label{eq:irad_p}
\end{equation}
where $F_1$ is the incident irradiance and $\mu_{0,\mathrm p}$ is the cosine of the incidence angle at the given location on the planet. 
The effect of time-varying planetary albedo is discussed in section~\ref{sss:lim_planet}. 

We model the scattered light from the ring by accounting for radiative transfer through a ring disk, following \citet{Arnold2004}. 
Similarly to \citet{Arnold2004}, we adopt the single-scattering approximation \citep{Chandrasekhar1960}. 
In reality, the optical depth of the ring can be comparable to or greater than unity, and multiple scattering can contribute to the overall brightness; however, its effect is expected to be secondary for the rocky, low-albedo ring particles assumed here ($a_{\mathrm{r}} = 0.1$). 
The radiance $I$ observed from the ring direction is given by
\begin{equation}
\begin{aligned}
|\mu_1| I ={}& p(\alpha) a_{\mathrm{r}} F_1 \\
&\times
\begin{cases}
\dfrac{|\mu_0||\mu_1|}{|\mu_0|+|\mu_1|}
\left\{1-\exp\left[-\tau\left(\dfrac{1}{|\mu_0|}+\dfrac{1}{|\mu_1|}\right)\right]\right\} \\
\hfill (\mu_0\mu_1>0), \\[6pt]
\tau\exp\left(-\dfrac{\tau}{|\mu_0|}\right) \\
\hfill (\mu_0\mu_1<0,\ |\mu_0|=|\mu_1|), \\[6pt]
\dfrac{|\mu_1||\mu_0|}{|\mu_1|-|\mu_0|}
\left\{\exp\left(-\dfrac{\tau}{|\mu_1|}\right)-\exp\left(-\dfrac{\tau}{|\mu_0|}\right)\right\} \\
\hfill (\mu_0\mu_1<0,\ |\mu_0|\neq|\mu_1|),
\end{cases}
\end{aligned}\label{eq:irad}
\end{equation}
where $p(\alpha)$ is the scattering phase function as a function of phase angle $\alpha $, normalized such that its integral over all scattering directions is unity. 
The Bond albedo of the particles, $a_{\mathrm{r}}$, is the fraction of the intercepted starlight that is scattered. 
The terms $\mu_0$ and $\mu_1$ represent the cosines of the angles of incident and scattered light with respect to the ring normal, respectively, and are calculated as
\begin{align}
\mu_0 &= -\sin\zeta \sin(\varphi-\lambda), \label{eq:mu0} \\
\mu_1 &= \cos i \cos\zeta + \sin i \sin\zeta \sin\lambda. \label{eq:mu1}
\end{align}
The phase angle $\alpha$, defined as the angle between the star, the planet, and the observer, is calculated as:
\begin{equation}
    \cos\alpha = \sin i \cos\varphi. \label{eq:alpha}
\end{equation}
Note that $F_1$ is a common multiplicative factor in the scattered light from both the planet (equation~(\ref{eq:irad_p})) and the ring (equation~(\ref{eq:irad})),  and thus its exact value does not affect the normalized scattered light curves.

The difference from \citet{Arnold2004} lies in the factor $p(\alpha)$. 
The model by \citet{Arnold2004} assumed isotropic scattering for the individual particles, setting $p(\alpha)=1/(4\pi)$. 
In this study, however, we consider the macroscopic ring particles that are significantly larger than the wavelength, as is the case for the major Saturnian rings, and approximate each ring particle by a small Lambert sphere \citep[e.g.,][]{Miller+2024}. 
Thus, $p(\alpha )$ can be written as: 
\begin{equation}
    p(\alpha) = \frac{2}{3\pi} \frac{(\pi-\alpha)\cos\alpha + \sin\alpha}{\pi}. \label{eq:p}
\end{equation}
Physically, this scattering phase function has enhanced backscattering, corresponding to the ``full phase'' of individual particles. 
Lambertian scattering is indeed observed at the outer zone of Saturn’s A ring \citep{Dones1993}, as commented by \citet{Arnold2004}. 
Although this model does not include the opposition surge, enhanced scattering near $\alpha \sim 0^{\circ }$ as observed for Saturnian ring particles, this effect occurs only near the superior conjunction of nearly edge-on orbits, and is therefore of little importance for direct-imaging observations of exoplanets. 
The scattering phase function of equation (\ref{eq:p}) is also qualitatively consistent with the ray-tracing-based model of \citet{Dyudina2005}, where the scattering by the ring increases toward small phase angles (their figure 2). 
A comparison between the light curves of our model and theirs is given in appendix~\ref{sec:app_dyu}. 
We note that the ring reflectivity in the model of \citet{Dyudina2005} increases again toward large phase angles ($\alpha\gtrsim100^\circ$ in their figure 2, which is computed for grazing illumination), which is not captured in our model. 
This may be due to the doubly back-scattered light, and if this is the case, this component would be suppressed in our nominal case with a low ring albedo. 
We ignore this component, while noting the possible underestimation of the light scattered by the ring at large phase angles.

Before integrating the radiance from each cell, we account for mutual shadowing. 
Depending on the illumination geometry, the planet blocks incoming starlight, casting a shadow onto portions of the ring. 
The radiance of any grid cell on the ring that falls within this planetary shadow is set to zero. 
In contrast, the radiance from the planetary surface shadowed by the ring is computed with equation~(\ref{eq:irad_p}) but with $F_1$ replaced by $F_1 \exp(-\tau /|\mu_0 |)$.
Finally, the flux coming through the ring disk is attenuated by the slant optical depth of the ring. 

For the sake of simplicity, we neglect mutual illumination between the planet and the ring, i.e., starlight scattered by the planet onto the ring and vice versa. Relative to the primary scattered starlight, such light is reduced by one additional albedo factor ($a_{\mathrm{p}}$ for light from the planet illuminating the ring and $a_{\mathrm{r}}$ for light from the ring illuminating the planet) and by a solid-angle factor. Its contribution to the light curve is therefore expected to be small compared to the major light-curve features. 

\subsection{Thermal emission model}
\label{sec:thermal}

To calculate the thermal emission from the system, we approximate the planet as an isothermal sphere with a constant temperature, $T_{\mathrm{p}}$, and consider the blackbody emission at this temperature. 
The effect of time variation of planetary light is discussed in section~\ref{sss:lim_planet}. 

For the circumplanetary rings, we consider the situation consistent with our scattered light model. Specifically, we assume that macroscopic ring particles are uniformly distributed within a geometrically thin disk. 
Although the thermal behavior of ring particles is governed by complex heat transfer processes, we make several simplifying assumptions to keep the problem tractable.

The first assumption is that each ring particle has a uniform surface temperature, $T_{\mathrm r}$.
This assumption is reasonable when internal heat conduction redistributes energy across a particle faster than the particle cools radiatively. We evaluate this condition in the following. 
The characteristic conduction timescale across a particle is $t_{\mathrm{cond}}\sim R_{\mathrm r}^2/\kappa$, where $\kappa$ is the thermal diffusivity and $R_{\mathrm r}$ is the ring particle size.
The thermal diffusivity of the regolith-covered icy particles in Saturn's rings is estimated to be $\sim 10^{-9}$~m$^2$~s$^{-1}$ \citep{Ferrari2005,Morishima2009}, while that of rocky asteroids and meteorites typically ranges from $10^{-7}$ to $10^{-6}$~m$^2$~s$^{-1}$ \citep[e.g.,][]{Soini+2020,Ishizaki+2023}.
Adopting $\kappa = 10^{-7}$~m$^2$~s$^{-1}$ yields $t_{\mathrm{cond}}\sim 10^3$~s for $R_{\mathrm r}=1$~cm and $\sim 10^7$~s for $R_{\mathrm r}=1$~m.
The radiative cooling timescale of a particle is $t_{\mathrm{rad}}\sim \rho c R_{\mathrm r}/(12\varepsilon\sigma T^3)$, where $\rho c$ is the volumetric heat capacity,  $\varepsilon$ is the emissivity, and $\sigma $ is the Stefan-Boltzmann coefficient; for $\rho c\sim 10^6$~J~m$^{-3}$~K$^{-1}$ and $T=300$~K, $t_{\mathrm{rad}}\sim 5\times10^2$~s for $R_{\mathrm r}=1$~cm, and it scales linearly with $R_{\mathrm r}$.
Thus, $t_{\mathrm{cond}}$ becomes comparable to or longer than $t_{\mathrm{rad}}$ for $R_{\mathrm r}\gtrsim 1$~cm.
It can also exceed the spin period of ring particles, which is $\sim10^3$~s for rapid rotators \citep{Morishima+2010}. 
Therefore, a substantial latitudinal temperature gradient may persist in particles larger than a few centimeters.

The longitudinal temperature variations associated with periodic illumination can be evaluated separately using the thermal parameter $\Theta \equiv \Gamma \sqrt{2\pi / P_{\mathrm{spin}}}/(\varepsilon \sigma T_{\rm SS}^3)$, where $\Gamma$ is the thermal inertia and $T_{\rm SS}$ is the subsolar temperature \citep{Spencer+1989}.
Using $\Gamma = 300\,\text{J}\,\text{m}^{-2}\,\text{s}^{-1/2}\,\text{K}^{-1}$ from $\Gamma = \rho c \sqrt{\kappa }$, 
together with $P_{\mathrm{spin}}=10^3$~s and $\varepsilon\simeq1$, we obtain $\Theta \sim 7.6$ for $T_{\rm SS}=380$~K. 
In the semi-infinite heat conduction approximation, which holds when the thermal skin depth $\delta=\sqrt{\kappa P_{\mathrm{spin}}/\pi}\approx 0.6$~cm is much smaller than $R_{\mathrm r}$, 
this value of $\Theta $ corresponds to a peak-to-trough temperature variation of less than 20\% relative to the mean temperature at the equator when the spin axis is perpendicular to the direction of the incident stellar radiation \citep[see figure~2 of][]{Spencer+1989}; 
the longitudinal temperature variations are thus moderately reduced.
Overall, we adopt a uniform surface temperature as a first-order approximation for computational tractability, while acknowledging that its validity depends on particle size, spin state, and thermal properties. 
We further discuss the uncertainty associated with this assumption in section~\ref{sec:limitations}.

The second assumption is that the temperature of the ring particles responds instantaneously to passages through the planetary shadow: particles entering the shadow immediately lose the stellar heating, and those leaving it immediately regain it. 
The importance of shadow-induced cooling is characterized by the thermal relaxation timescale of the ring particles, $t_{\mathrm {relax}}$, relative to the duration of each passage, $t_{\mathrm {shadow}}$.
In our setup, $t_{\mathrm {shadow}}$ is at most $\sim 1$--$2$~hours.
During a passage, only a surface layer of thickness $l\sim\sqrt{\kappa t_{\mathrm {shadow}}}$ ($\sim2$~cm for $\kappa=10^{-7}$~m$^2$~s$^{-1}$ and $t_{\mathrm {shadow}}=1$~hr) is expected to be thermally affected, provided $R_{\mathrm r}\gg l$.
Treating this layer as cooling uniformly through thermal emission, the relaxation time is $t_{\mathrm {relax}}\sim \rho c\, l/(4\varepsilon\sigma T^3)\sim\Gamma\sqrt{t_{\mathrm {shadow}}}/(4\varepsilon\sigma T^3)\sim 1$~hour for $\Gamma= 300\,\text{J}\,\text{m}^{-2}\,\text{s}^{-1/2}\,\text{K}^{-1}$ and $T=300$~K, which is comparable to $t_{\mathrm {shadow}}$.
Thus, the surface temperature can drop appreciably (by up to a few tens of percent) during a passage. 
The drop is partially mitigated by thermal radiation from the planet and the surrounding ring particles. 
Because $t_{\mathrm{relax}}$ is comparable to $t_{\mathrm{shadow}}$, real particles cool gradually in the shadow and warm up gradually after leaving it. Our model, in which particles entering the shadow immediately lose the stellar heating and cool to the equilibrium temperature set by the planetary and diffuse heating alone, therefore represents the limit of maximal cooling and gives a conservative estimate of the ring emission. We also calculated the light curves without any cooling in the shadow, the opposite limit, and found that the total flux differs by up to $\approx14$\% at some orbital phases. The actual effect of the planetary shadow lies between these two limits, and the qualitative features of the light curves are the same in both.

The third assumption is that the ring temperature responds approximately instantaneously to changes in stellar illumination over the planetary orbital period.
For an orbital period of approximately 1~yr, the corresponding thermal skin depth, $\delta_{\mathrm{orb}}=\sqrt{\kappa P_{\mathrm{orbit}}/\pi}$, is approximately 1~m for $\kappa=10^{-7}$~m$^{2}$~s$^{-1}$.
Since $t_{\mathrm{cond}}\lesssim P_{\mathrm{orbit}}$ and $t_{\mathrm{rad}}\ll P_{\mathrm{orbit}}$ for such particles, those with radii smaller than this depth can closely track the slowly varying illumination, although the validity depends on their thermal properties.

To determine the temperature of the ring particles at different locations of the disk, we treat the disk-normal column of the ring at radius $r$ independently, and solve for a quasi-static thermal profile at each column. 
The radial variation in the heating thus enters our model only through the dependence of the slab solution on $r$. 
This approximation is justified as follows: although the heating varies with $r$ because of the planetary irradiation, it does so over a length scale of $\sim R_{\mathrm{p}}$, whereas the vertical thickness of a geometrically thin planetary ring is many orders of magnitude smaller. 
Thermal radiation can therefore travel a radial distance comparable to the characteristic radial scale $\sim R_{\mathrm{p}}$ within the ring only in nearly grazing directions, in which it is strongly attenuated. 
The radial radiative coupling between neighboring columns is therefore expected to be weak.

\begin{figure}[h]
\begin{center}
\includegraphics[width=0.99\columnwidth]{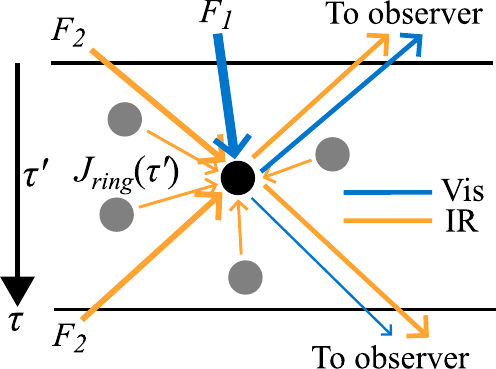}
\end{center}
\caption{
Cross-sectional schematic of the ring and the light paths considered in our model. The blue arrows indicate scattered light observed at visible wavelengths, while the orange arrows indicate thermal emission observed at infrared wavelengths. The black circle at the center represents a single ring particle located at an optical depth of $\tau'$ below the ring surface.
}
\label{fig:cross}
\end{figure}

We introduce a $\tau '$ coordinate perpendicular to the disk plane, measured from the currently illuminated side of the ring (figure~\ref{fig:cross}). 
For a ring particle at a distance $r$ from the host planet, and at an optical depth $\tau '$, the thermal equilibrium is 
\begin{equation}
4\sigma T(\tau')^4 = (1-a_{\mathrm{r}}) F_1  \exp\left(-\frac{\tau'}{|\mu_0|}\right) + F_2(\tau') + 4\pi J_{\mathrm {ring}}(\tau'),
\label{eq:thermal_equilibrium}
\end{equation} 
where $F_1$ is again the stellar flux at the planetary orbit (without attenuation by the ring particles), $F_2$ is the thermal flux from the planet, and $J_{\mathrm {ring}}(\tau')$ is the mean intensity (averaged over solid angle) of the thermal radiation field caused by the thermal radiation of ring particles. 
The factor $(1-a_{\mathrm{r}})$ represents the absorption efficiency in the visible domain, whereas the planetary radiation (second term) is fully absorbed because the ring albedo is assumed to be zero in the thermal infrared. Here and in the equations below, $\mu_0$ stands for $|\mu_0|$. 
Each term on the right-hand side is described in more detail in the following. 

The stellar flux at the planetary orbit without attenuation by the ring particles is simply:
\begin{align}
F_1 &=\sigma T_s^4 (R_s/a)^2 , \label{eq:F1}
\end{align}
where $T_s$ and $R_s$ are the temperature and radius of the star, and $a$ is the orbital semi-major axis.

The expression of the planetary irradiation is more complex; due to the proximity of the planet, 
the planetary radiation arrives from the finite solid angle subtended by the planet and reaches a ring particle from both sides of the ring plane. 
We therefore evaluate the planetary irradiation as 
\begin{align}
F_2(\tau') = \frac{\sigma T_\mathrm{p}^4}{\pi} \biggl[ &\int_{\mathrm{north}} \exp\left(-\frac{\tau'}{|\mu|}\right) d\Omega \notag\\
+ &\int_{\mathrm{south}} \exp\left(-\frac{\tau-\tau'}{|\mu|}\right) d\Omega \biggr],
\label{eq:F2}
\end{align}
where $d\Omega$ is the solid angle element of the direction from which the planetary radiation arrives, and $\mu$ is the cosine of the angle between that direction and the ring normal. 
The subscripts ``north'' and ``south'' denote the integrals over the parts of the planetary disk, as seen from the particle, that lie on the illuminated ($\tau'=0$) and unilluminated ($\tau'=\tau$) sides of the ring plane, respectively; note that these labels refer to the sides of the ring plane and differ from the northern hemisphere defined in section~\ref{sec:sys_config}. 
The evaluation of this integral is described in appendix~\ref{sec:app_F2}. 
In the limit of no attenuation ($\tau\to0$) and $r \gg R_{\mathrm{p}}$, equation~(\ref{eq:F2}) reduces to the familiar form $F_2=\sigma T_{\mathrm{p}}^4 (R_{\mathrm{p}}/r)^2$. 
For our fiducial thermal model, the planetary heating is, on average, more than an order of magnitude weaker than the stellar heating for $\tau\sim1$ (figure~\ref{fig:frac} in section~\ref{sec:thermal_limit}).
We note that the heating contributions from scattered light from the planetary surface and multiply scattered light among the ring particles are excluded from our model, as their contributions are expected to be small compared to the primary heating sources described above.

We now model $J_{\mathrm {ring}}(\tau')$. 
We treat the ring at each radial distance as a local plane-parallel slab and decompose the radiation field into the external beams from the star and the planet, whose attenuation is computed exactly (equations~(\ref{eq:thermal_equilibrium}) and (\ref{eq:F2})), and the diffuse field emitted by the ring particles themselves, $J_{\mathrm {ring}}$. For the diffuse field, we adopt the Eddington approximation, which allows the temperature profile to be obtained analytically. The validity of this approximation is discussed in section~\ref{sec:thermal_limit}.

The radiation field $J_{\mathrm{ring}}(\tau')$ then satisfies the following equation:
\begin{equation}
\frac{1}{3}\frac{d^2 J_{\mathrm {ring}}(\tau')}{d\tau'^2} = J_{\mathrm {ring}}(\tau') - B(T(\tau')) = J_{\mathrm {ring}}(\tau') - \frac{\sigma}{\pi}T(\tau')^4.
\label{eq:Jring}
\end{equation}
Substituting $T(\tau ')$ from equation~(\ref{eq:thermal_equilibrium}) into equation~(\ref{eq:Jring}) yields a second-order differential equation for $J_{\mathrm {ring}}$, which can be solved analytically with the boundary conditions
\begin{equation}
J_{\mathrm {ring}}(0)=\frac23\dv{J_{\mathrm {ring}}}{\tau'}\left|_{\tau'=0},\quad J_{\mathrm {ring}}(\tau)=-\frac23\dv{J_{\mathrm {ring}}}{\tau'}\right|_{\tau'=\tau}.
\end{equation}
Because this equation is linear in the heating terms, the solution can be constructed by superposing the contributions of the stellar beam and of the individual beams of planetary radiation arriving from each direction $d\Omega$ (appendix~\ref{sec:app_T}).

The temperature profile is then obtained as
\begin{align}
T(\tau') &= \left[ \frac{1}{\sigma} \left\{ \frac{(1-a_{\mathrm{r}})F_1}{4}(1-3\mu_0^2)\exp\left(-\frac{\tau'}{\mu_0}\right) \right.\right.\notag\\&+ \left.\left. C_1\tau' + C_2 + Q_\mathrm{p}(\tau') \right\} \right]^{\frac{1}{4}}, \label{eq:T}\\
\text{where} \quad C_1 &= \frac{3}{3\tau+4} \frac{(1-a_{\mathrm{r}})F_1}{4}\mu_0 \notag\\&\times\left\{ (3\mu_0-2)\exp\left(-\frac{\tau}{\mu_0}\right) - (3\mu_0+2) \right\}, \\
C_2 &= \frac{2}{3}C_1 + \frac{(1-a_{\mathrm{r}})F_1}{4}\mu_0(3\mu_0+2),
\end{align}
and $Q_{\mathrm p}(\tau')$ is the contribution of the planetary heating,
\begin{align}
Q_{\mathrm p} (\tau') &= \frac{\sigma T_{\mathrm p}^4}{4\pi} \int_{\mathrm north} \left[ \mu(3\mu+2) + \mu(3\mu-2)\exp\left(-\frac{\tau}{\mu}\right) \right.\notag\\
&\left. +(1-3\mu^2)\left\{ \exp\left(-\frac{\tau'}{\mu}\right) + \exp\left(-\frac{\tau-\tau'}{\mu}\right) \right\} \right] d\Omega. \label{eq:Phi_p}
\end{align}
Here we have used the symmetry of the planetary disk with respect to the ring plane to express the contributions from both sides as a single integral over the northern part, where $\mu>0$. Because $Q_{\mathrm p}$ does not depend on the orbital phase, it needs to be evaluated only once for each $r$.

Using the derived temperature profile, we integrate the thermal emission from the ring particles to calculate the emerging radiance $\mu_1I$. 
We distinguish between two geometric configurations depending on whether the observer views the illuminated side of the ring ($\mu_0\mu_1>0$) or the unilluminated side ($\mu_0\mu_1<0$):
\begin{equation}
|\mu_1| I =
\begin{cases}
\int_0^\tau B_x(T(\tau')) \exp\left(-\frac{\tau'}{|\mu_1|}\right) d\tau' & (\mu_0\mu_1 > 0), \\
\int_0^\tau B_x(T(\tau')) \exp\left(-\frac{\tau-\tau'}{|\mu_1|}\right) d\tau' & (\mu_0\mu_1 < 0), 
\end{cases}\label{eq:I_therm}
\end{equation}
where $B_x$ is the Planck function at the observing wavelength $x$.
We assume the same vertical optical depth for the ring in the visible and thermal infrared domains, as expected for the macroscopic ring particles considered in this study.

To validate our thermal emission model, we applied it to Saturn's B ring using the known physical parameters of Saturn, assuming $\tau=2$, $a_{\mathrm{r}}=0.5$ (close to the particle Bond albedo of 0.56 estimated for the B ring; \citealt{Cuzzi2009}), a heliocentric distance of 9.54~au, a solar elevation angle of $26.7^\circ$ ($\mu_0=0.45$, the maximum for Saturn), and Saturn's emission as a blackbody at its effective temperature of 95~K \citep{Hanel1983}.
We obtained particle temperatures of $\approx87$--88~K on the illuminated side and $\approx61$--65~K on the unilluminated side, with a vertically averaged temperature (the fourth root of the mean of $T^4$ over $\tau'$) of $\approx74$--76~K, for $r=1.53$--$1.95\,R_{\mathrm{S}}$, where $R_{\mathrm{S}}$ is the radius of Saturn.
These values are broadly consistent with the illuminated- and unilluminated-side temperatures of 80--95~K and 65--75~K measured by Cassini/CIRS (\citealt{Leyrat2008}, their figures 2 and 3), although our unilluminated-side temperatures are slightly lower. 
Note that, for Saturn's rings, the heating by the planet is about 10\%--20\% of the solar heating in our model, so that this comparison mainly tests our treatment of the stellar heating.

We have considered the thermal emission from ringed exoplanets under two distinct observational scenarios: near-infrared observations of young, self-luminous planets targeted primarily by ground-based telescopes or JWST, and mid-infrared observations of mature, cooler planets targeted by future missions such as LIFE.
However, the former type of observation poses two challenges in detecting exorings.
First, the intense thermal radiation from the self-luminous host planet predominantly determines the ring's brightness temperature, resulting in a nearly constant ring brightness over the orbit and thus no variations characteristic of exorings. Second, the ring's thermal emission at these wavelengths is expected to be much fainter than that of the host planet.
Therefore, in the following, we focus on direct-imaging observations of thermal emission from cooler, mature planets with rings and estimate the brightness at a wavelength of 10~$\mu$m. 

\subsection{Diagnostics for ring signatures}
\label{sec:criteria}

To assess the detectability of planetary rings based on their signatures in the light curves, we consider two diagnostics corresponding to two observational strategies. 
Both diagnostics are based on the likelihood of the mock data of a ringed planet under a ringless planet model. 
A statistically significant discrepancy between the (ringless) model and the data is taken as evidence for the presence of a ring. 

In all cases, we assume independent Gaussian photometric errors with a standard deviation of $\sigma _d$ for each data point in the light curves. 
For the sake of simplicity, we assume a constant absolute uncertainty, independent of the planetary brightness, as would be expected when photon noise from the planet is not the dominant noise source. 
The noise level is expressed in the same units as the normalized light curves (i.e., the $y$-axis in figure~\ref{fig:lc}). The specific values adopted are explained later in this section.

The first diagnostic is based on the asymmetry of the light curves of ringed planets and considers the difference in brightness between two quadratures ($\varphi=\pm 90^\circ$), defined as 
$\Delta F_{\mathrm{quad}} \equiv |F(\varphi=+90^\circ) - F(\varphi=-90^\circ)|$. 
We choose to compare the two quadratures because they correspond to the maximum angular separations from the host star, where observations are least affected by the inner working angle (IWA) of the instrument. 
For a uniform ringless planet on a circular orbit, the fluxes at the two quadratures are identical. Thus, a non-zero $\Delta F_{\mathrm{quad}}$ can be a signature of a ring. Since the difference between two independent measurements has a noise standard deviation of $\sqrt{2}\sigma_d$, we define the signal-to-noise ratio (\textit{S/N}) of this signature as
\begin{equation}
S_{\mathrm{quad}} \equiv \frac{\Delta F_{\mathrm{quad}}}{\sqrt{2}\,\sigma_d}.
\label{eq:S_quad}
\end{equation}
This diagnostic has the advantage of requiring only a small number of observations, although using information from only two orbital phases may reduce its 
sensitivity to certain combinations of geometric parameters.

The second diagnostic considers the situation where the light curve is sampled at $n=10$ epochs evenly spaced over the orbit. We fit a ringless planet model to the light curve of the ringed planet by least squares and compute the minimum chi-square,
\begin{equation}
\chi^2_{\mathrm{min}} = \sum_{k=1}^{n} \frac{(d_k - m_k)^2}{\sigma_d^2},
\label{eq:chi2min}
\end{equation}
where $d_k$ and $m_k$ are the fluxes of the ringed planet and of the best-fit ringless model at the $k$-th epoch.
For scattered light, the ringless model is the phase curve of a Lambert sphere (equation~(\ref{eq:p})), with the phase angle given by equation~(\ref{eq:alpha}). Assuming that $i$ is known from astrometry, it has two free parameters: the light curve amplitude ($\propto a_{\mathrm{p}} R_\mathrm{p}^2$), which represents the brightness of the planet, and a baseline flux offset, which represents an additional flux that does not vary with orbital phase. 
The offset is conservatively included to account for a phase-independent part of potential systematic uncertainties in the baseline arising from residual speckles and exozodiacal light. 
Because both parameters represent physical fluxes, they are constrained to be non-negative. Without this constraint, the fit could absorb part of the ring signal by combining an excessively large amplitude with a negative offset; this is most pronounced for nearly face-on orbits, for which the ringless phase curve is nearly flat, but it also lowers the significance for inclined orbits. 
For thermal emission, a ringless planet is an isothermal sphere with a flat light curve, whose only free parameter is its constant planetary flux. Hence only the orbital variation of the ring flux, and not its persistent flux excess, contributes to $\chi^2_{\mathrm{min}}$ (see section~\ref{ss:dis_bias}).
We convert $\chi^2_{\mathrm{min}}$ into the significance $S_{\mathrm{LC}}$, taking into account the $\nu=n-p$ degrees of freedom of the fit, where $p$ is the number of free parameters ($\nu=8$ for scattered light and $9$ for thermal emission; appendix~\ref{sec:app_S}).
This strategy is observationally demanding, but enhances the sensitivity to rings. 
It should be noted that, for inclined orbits, observations at some orbital phases may be challenging because the projected star--planet separation falls below the instrument's IWA.
To assess the impact of this limitation, we also evaluated $S_\mathrm{LC}$ for ten epochs evenly spaced over the portion of the orbit where the projected separation exceeds $0.8a$ (hereafter the restricted sampling), adopting the same $\sigma_d$ as for the full-orbit sampling.
Because the minimum projected separation is $a\cos i$, part of the orbit becomes inaccessible for $i>\arccos (0.8)\approx37^\circ$, and the accessible phases are increasingly confined to the vicinity of the quadratures as the orbit approaches edge-on. 
The results are shown in figure~\ref{fig:criteria} below (dashed lines) and discussed in section~\ref{sec:idep}; elsewhere we assume full orbital phase coverage to isolate the effects of ring geometry from those of incomplete phase coverage.

Using the diagnostics defined above, we examine how the detectability of ring signatures depends on the geometric parameters $\zeta$, $\lambda$, and $i$. 
We regard a value greater than 5 for either diagnostic as an indication of a possible ring signature. 
This threshold corresponds to the same false-alarm and detection probabilities for both diagnostics (appendix~\ref{sec:app_S}). 

The observational noise level $\sigma_d$ required to reach this threshold depends strongly on the diagnostic and the observational regime (scattered light or thermal emission). 
To better illustrate the geometric dependence of each diagnostic, we adopt a different value of $\sigma_d$ for each combination of diagnostic and observational regime. 
Specifically, we choose $\sigma_d$ such that, at $i=30^\circ$, the probability of exceeding this threshold is approximately 0.5 for spin orientations distributed isotropically (i.e., with a prior proportional to $\sin\zeta$ for $0^\circ\le\zeta\le90^\circ$ and uniform in $0^\circ\le\lambda<360^\circ$).
This yields $1/\sigma_d=17.8$ and $8.0$ for $S_{\mathrm{quad}}$ and $S_{\mathrm{LC}}$ in scattered light, and $1/\sigma_d=12.2$ and $2.5$ in thermal emission, respectively. 
These values of $\sigma_d$ also provide estimates of the typical observational precision needed to apply each diagnostic.

We then investigate the detection probability marginalized over $\zeta $ and $\lambda $ as a function of $i$, since these two parameters are unknown a priori. 
The resulting dependence on $i$ could provide guidance for prioritizing targets in searches for planetary rings, when multiple targets are available. 
We assume a uniform prior distribution for $\lambda$. For the obliquity $\zeta$ ($0^\circ \leq \zeta \leq 90^\circ$), an isotropic distribution in three-dimensional space yields a prior proportional to $\sin\zeta$. 
Motivated by the expectation that the planetary spin axis tends to align with the orbital normal as a result of formation in a protoplanetary disk, we multiply this isotropic distribution by a Gaussian factor centered at $\zeta=0^\circ$ with a standard deviation $\sigma_\zeta$. 
We consider $\sigma_\zeta = 30^\circ$ (Saturn-like) and $100^\circ$ (a broad distribution). 
For a narrow obliquity distribution with $\sigma_\zeta = 3^\circ$ (Jupiter-like), the ring receives nearly grazing incidence and is hardly detectable with either diagnostic; we therefore do not show this case. 

By integrating over these prior distributions of $\zeta$ and $\lambda$, we compute the detection probabilities $P_{\mathrm{quad}}(i)$ and $P_{\mathrm {LC}}(i)$, defined as the prior-weighted fractions of spin orientations
with $S_{\mathrm{quad}}>5$ and $S_{\mathrm {LC}}>5$, respectively.
In addition, to quantify how robustly the rings can be detected, we compute the expectation values of the significances over the same prior distributions, $\langle S_{\mathrm{quad}}\rangle(i)$ and $\langle S_{\mathrm{LC}}\rangle(i)$. 
Whereas $P_{\mathrm{quad}}$ and $P_{\mathrm{LC}}$ count only whether the threshold is exceeded, the expectation values also reflect by how much it is exceeded, or missed. 
Note that $S_{\mathrm{quad}}$ and thus $\langle S_{\mathrm{quad}}\rangle$ scale as $\sigma_d^{-1}$, whereas $S_{\mathrm{LC}}$ depends nonlinearly on $\sigma_d$ (appendix~\ref{sec:app_S}).

\section{Results}
\label{sec:results}

\subsection{Key characteristics of the light curves}
\label{sec:key}

We first demonstrate the general behavior of light curves for a representative ringed planet. Figure~\ref{fig:lc} shows the scattered and thermal emission light curves over one full orbit for a system with parameters $\zeta=30^\circ$, $i=45^\circ$, $\lambda=0^\circ$, and $\tau=1$. The flux on the vertical axis is normalized by the flux of a ringless planet at maximum elongation (quadrature, $\varphi=\pm 90^\circ$). The contributions from the planet and the ring are plotted separately to highlight how the ring alters the total light curve morphology.

\subsubsection{Scattered light curves}
\label{sec:key_scat}

The scattered light curve of a ringless planet with a Lambertian surface (black dotted line in the upper panel of figure~\ref{fig:lc}) peaks at $\varphi = 0^\circ$, where the phase angle $\alpha$ is minimized.
In contrast, the scattered light curve of a ringed planet (black solid line) is non-monotonic and exhibits multiple local maxima, qualitatively consistent with previous studies \citep[e.g.,][]{Arnold2004, Dyudina2005}. 
This light curve can be decomposed into contributions from the planet (red) and the ring (blue).
The planetary contribution weakens relative to the ringless case due to the shadowing and blocking effects of the ring disk. 
The ring contribution exhibits two characteristic peaks and valleys.

The double-peaked nature of the ring light curve can be understood by examining equation~(\ref{eq:irad}). 
When the planet possesses a non-zero obliquity ($\zeta \neq 0$), $\mu_0$ varies sinusoidally along the orbit (equation~(\ref{eq:mu0})) and vanishes at the equinoxes, while $\mu_1$ remains constant.
At the equinoxes, starlight strikes the ring edge-on ($\mu_0=0$), causing the contribution of the ring to the light curve in equation~(\ref{eq:irad}) to disappear. Between consecutive equinoxes, the ring brightens and subsequently dims as the illuminated surface area presented to the star varies, thereby producing two distinct photometric peaks over a full orbit.
While the equinoxes determine the exact moments when the ring contribution vanishes, the photometric peaks do not necessarily occur at the intermediate solstices. Instead, the peak timing is modulated by the scattering phase function (equation~(\ref{eq:p})), which reaches its maximum at superior conjunction. Consequently, the ring peaks are skewed from the solstices toward $\varphi = 0^{\circ }$.
Furthermore, the two peaks generally differ in amplitude. This asymmetry arises because the observer sees the illuminated face of the ring (diffuse reflection) during one half of the orbit and the unilluminated face (diffuse transmission) during the other half (equation~(\ref{eq:irad})). The peak observed when the illuminated face is oriented more favorably toward the observer is typically higher. 
The combination of these geometric and scattering effects generates the asymmetric, double-peaked signature of the light curves of a ringed planet.

The behavior of our scattered light curves for ringed planets is broadly consistent with previous studies, while the different scattering assumptions lead to quantitative differences. 
While the model of \citet{Arnold2004} produces the same number of local maxima (minima) as ours, their assumption of isotropic scattering confines the ring-induced peaks to the solstices, and the contrast between the two maxima is smaller in their model than in our model. 
Our ring brightness is 8/3 times that of isotropic scattering at full phase ($\alpha=0^\circ$), with all other parameters being equal. 
These properties are consistent with the ring model by \citet{Dyudina2005}. Indeed, when the planet and the ring structure are set to those of Saturn in the geometry of figure 8 of \citet{Dyudina2005}, our model reproduces the timing of the ring-induced maximum and of the transition to dimming in their light curve better than the isotropic phase function does, although the ring in our model is fainter (appendix~\ref{sec:app_dyu}). 
Thus, a simple modification of the scattering phase function of ring particles allows us to model the scattering properties of Saturn-like rings more realistically at little additional computational cost. 

The recent Roman-oriented models adopt simplifications complementary to ours: \citet{Lane2026} use an isotropically scattering slab without a particle phase function or mutual shadowing, whereas \citet{Hasler2026} treat the ring as an opaque reflector whose brightness does not depend on the incidence angle. Because the inclination dependence derived in this work is governed by the incidence and emission angles ($\mu_0$ and $\mu_1$) and, for full-orbit sampling in scattered light, also by the particle phase function (section~\ref{sec:idep}), we retain both dependences explicitly.

\subsubsection{Thermal emission light curves}
\label{sec:key_therm}

\begin{figure}[t]
\begin{center}
    \centering
    \includegraphics[width=0.99\columnwidth]{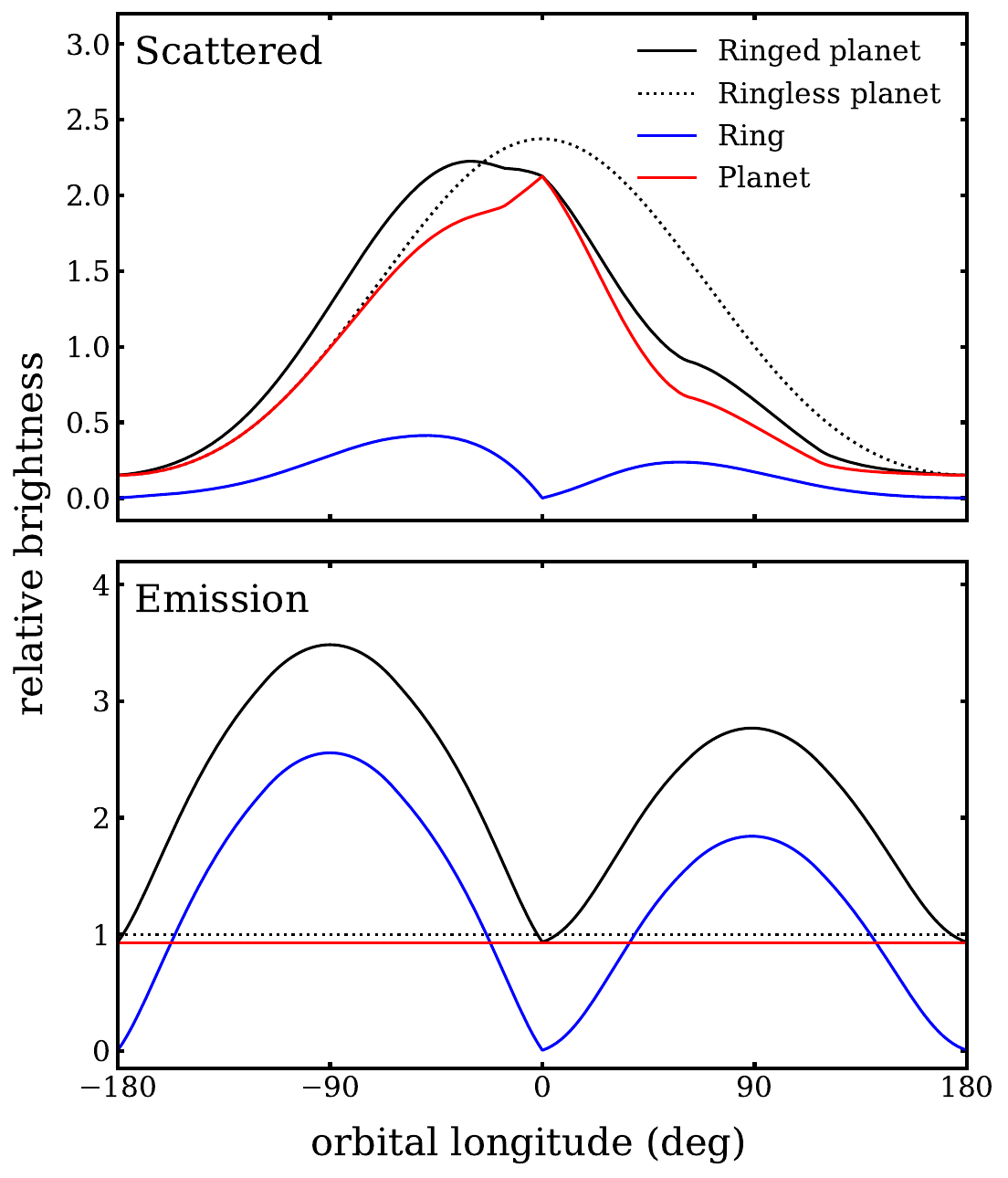}
\end{center}
\caption{
    Model light curves in scattered light (top panel) and thermal emission (bottom panel) plotted as a function of orbital longitude $\varphi$. The vertical axis represents the flux normalized by the flux of a ringless planet at quadrature ($\varphi=\pm90^\circ$). The red and blue lines denote the individual contributions from the planet and the ring, respectively. The solid black line shows the total light curve of the ringed planet, while the dotted black line indicates that of a ringless planet for comparison. The geometric parameters are set to $\zeta=30^\circ$, $i=45^\circ$, $\lambda=0^\circ$, and $\tau=1$.
    }
\label{fig:lc}
\end{figure}

The bottom panel of figure~\ref{fig:lc} shows the thermal emission light curves for a Saturn-sized planet with a temperature of 255~K orbiting a Sun-like star at 1~au, assuming the same geometric parameters as in the scattered case. 
Since our model assumes an isothermal spherical planet, whose temperature is not affected by the shadow of the ring, the planetary contribution is constant over the orbit, and all orbital variations arise from the ring. The planetary contribution is slightly smaller than the flux of a ringless planet because the ring obscures part of the planetary disk.
As the heating of the ring by the planet is, on average, weaker than that by the star, the ring brightness is largely controlled by the stellar incidence angle ($\mu_0$) and by the projected area of the ring seen by the observer ($\mu_1$), as in the case of scattered light.
Accordingly, the variation in the stellar incidence angle produces two peaks, one in each half of the orbit between equinoxes. 
The two peaks differ in height because the observer sees the warmer illuminated side in one half of the orbit and the cooler unilluminated side in the other. Unlike in scattered light, the thermal emission does not depend on the phase function, so that the peaks occur at the solstices. 
In this case, the ring contribution exceeds the planetary flux near the solstices by a factor of up to $\approx3$, whereas near the equinoxes the total flux falls slightly below that of a ringless planet.

\subsection{Parameter dependence}
\label{sec:param}

\begin{figure*}[ht]
\begin{center}
    \includegraphics[width=1.59\columnwidth]{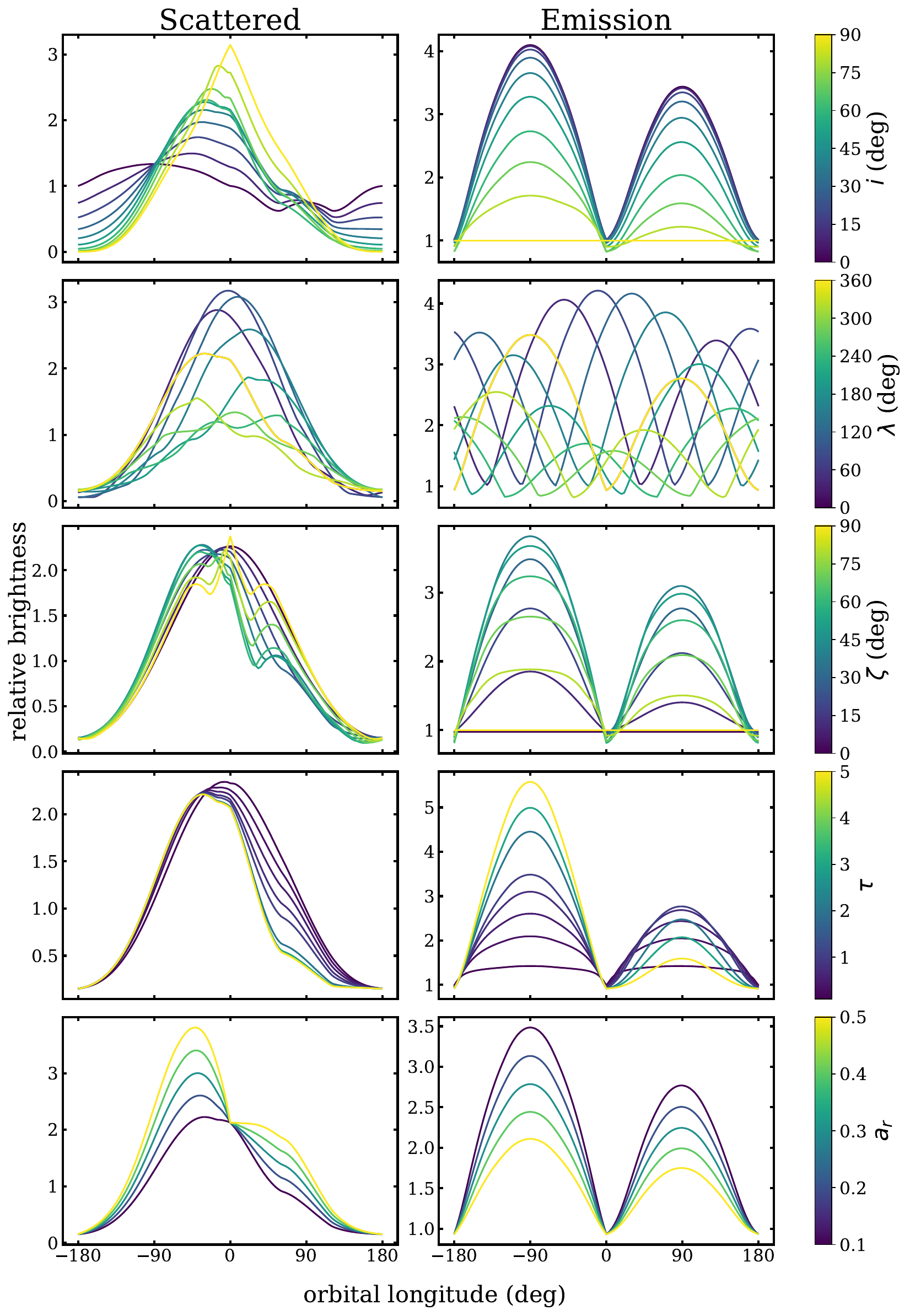}
\end{center}
\caption{
    Parameter dependence of ringed planet light curves. The axes are defined as in figure~\ref{fig:lc}, representing orbital longitude $\varphi$ and normalized flux. The left and right columns show the results for the optical and infrared bands, respectively. From top to bottom, the rows illustrate the variations due to inclination $i$, spin azimuth $\lambda$, obliquity $\zeta$, optical depth $\tau$, and ring particle albedo $a_{\mathrm{r}}$ (from 0.1 to 0.5). The color of each curve is scaled to the parameter value indicated by the color bar. For parameters not being varied, the values are fixed to the fiducial set: $\zeta=30^\circ$, $i=45^\circ$, $\lambda=0^\circ$, $\tau=1$, and $a_{\mathrm{r}}=0.1$.
    }
\label{fig:lcs}
\end{figure*}

The light curves of ringed planets vary strongly with system parameters. We computed light curves by varying one of the five parameters ($i$, $\lambda$, $\zeta$, $\tau$, $a_{\mathrm{r}}$) while fixing the others to the fiducial values used in figure~\ref{fig:lc} ($i=45^\circ, \lambda=0^\circ, \zeta=30^\circ, \tau=1$, $a_{\mathrm{r}}=0.1$). The results are summarized in figure~\ref{fig:lcs}, with scattered light curves in the left panels and thermal emission light curves in the right. Each row shows the dependence on a different parameter, with the color indicating its value as shown by the color bars. The effect of each parameter on the light curves is discussed below.

\subsubsection{Dependence on inclination $i$}
\label{sec:incl}

In the scattered light model, $i$ modulates the shape and amplitude of the planet's and ring's flux variation in a complex manner (figure~\ref{fig:lcs}, the first row). The orbital inclination controls the range of the phase angle $\alpha$. For small $i$ (i.e., closer to a face-on orbit), $\alpha$ remains nearly constant, reducing the variation in $p(\alpha)$. Consequently, the two peaks become evenly spaced in orbital longitudes and nearly symmetric in shape. 
The orbital inclination $i$ also determines the apparent area of the ring projected toward the observer via $\mu_1$ (equation~(\ref{eq:mu1})). 
$\mu _1$ vanishes when $i$, $\lambda $ and $\zeta $ satisfy the following equation:
\begin{equation}
    \cos \zeta = \frac{-\sin i\sin\lambda}{\sqrt{\sin^2i\sin^2\lambda+\cos^2i}}.\label{eq:i_zeta_lambda}
\end{equation}
Thus, for $\sin\lambda\le0$ and a given combination of $\zeta$ and $\lambda$, there exists a critical inclination $i$ at which the scattered light by the ring makes a negligible contribution to the light curve. 
For our adopted values of $\lambda$ and $\zeta $, this corresponds to $i \sim 90^{\circ }$, which explains why the peaks associated with the ring are strongly suppressed. 
The light curve in this case is slightly dimmer than that of a ringless planet due to shadows. 

For thermal emission, as in scattered light, the ring-induced component decreases as $i$ increases from $0^\circ$ to $90^\circ$ (figure~\ref{fig:lcs}, first row), because the projected area of the ring decreases with $\mu_1$ for the relatively small $\zeta$ adopted here. 
The effect of the obscuration of the planetary emission by the ring depends on the inclination. 
This obscuration is most effective at intermediate inclinations: for a nearly face-on ring, the ring, whose inner edge lies at $1.24\,R_\mathrm{p}$, does not overlap the planetary disk, while for a nearly edge-on ring, its projected area is small. As a result, near the equinoxes, where the emission from the ring is minimized due to the vanishing heating from the star (i.e., $\varphi = 0^{\circ }$ and $180^{\circ }$ in the top right panel of figure~\ref{fig:lcs}), the total flux falls below that of a ringless planet at intermediate inclinations. 
A minor effect of $\mu _1$ arises from the changes in the depths of the ring layers that contribute most to the total ring emission (equation~(\ref{eq:I_therm})). 
Because the temperature of the ring particles decreases from the illuminated side toward the unilluminated side, a more grazing viewing angle (smaller $\mu_1$) enhances the relative contribution from warmer (cooler) regions when the ring is viewed from the illuminated (unilluminated) side. Consequently, the brightness contrast between the two seasons increases as the ring is viewed more obliquely; this effect contributes to the $i$-dependence of the detectability (section~\ref{sec:idep}).

\subsubsection{Dependence on spin azimuth $\lambda$}
\label{sec:lambda}

$\lambda$ also affects the phase and amplitude of the peaks (figure~\ref{fig:lcs}, the second row) through its effects on $\mu _0$ and $\mu _1$. 
$\lambda$ shifts the phase of $\mu_0$ according to equation~(\ref{eq:mu0}) without changing its amplitude or while varying $\mu_1$ between $\cos(i+\zeta)$ and $\cos(i-\zeta)$, affecting the apparent size of the ring. 
In figure~\ref{fig:lcs}, the maximum of $\mu _0$ occurs at $\varphi=-90^\circ$ when $\lambda=0^\circ$. When $\lambda=90^\circ$, the maximum occurs at $\varphi=0^\circ$, aligning the ring-induced peak with the planetary peak, while $\mu_1$ is also maximized. Conversely, when $\lambda=270^\circ$, the peak shifts to $\varphi=\pm 180^\circ$ regardless of the values of $i$ and $\zeta$, where the scattering phase functions of the planet and the ring strongly suppress the scattered light, minimizing the impact of the ring on the light curves. 
Thus, the detectability of the ring depends strongly on the orientation of the spin axis, with the ring-induced peak being substantially suppressed at $\lambda = 270^{\circ }$.

The behavior of the thermal emission can be understood analogously to that of the scattered light. 
As the spin azimuth $\lambda$ advances from $0^\circ$ to $360^\circ$, the light curve continuously shifts its phase, while both its amplitude and the overall brightness of the system vary (the right panel of the second row in figure~\ref{fig:lcs}). 
The shift in the peak position is driven by the phase shift of $\mu_0$, while the peak height is governed primarily by the viewing geometry $\mu_1$. 
As $\lambda$ completes a full cycle, $\mu_1$ increases and then decreases, which drives the variation. 
Around $\lambda\approx270^\circ$, the ring is viewed most obliquely ($\mu_1=\cos(i+\zeta)$), so that the ring obscures a larger part of the planetary disk and the system appears dimmer overall.

\subsubsection{Dependence on obliquity $\zeta$}
\label{sec:obliquity}

$\zeta$ determines the variation amplitude of $\mu_0$. 
When $\zeta=0^\circ$ (i.e., the spin axis is aligned with the orbital axis), starlight continuously illuminates the ring edge-on, resulting in zero irradiance and thus no scattered light from the ring. 
This strongly reduces the detectability of the ring. 
Furthermore, for a given combination of $i$ and $\lambda$, the obliquity that satisfies equation~(\ref{eq:i_zeta_lambda}) yields $\mu _1=0$, causing the ring to disappear from view. 
We denote this critical obliquity by $\zeta _{\perp}$. 
For our fiducial case ($i=45^\circ, \lambda=0^\circ$), $\zeta_\perp \approx 90^\circ$. 
As $\zeta $ varies, the ring contribution to the total flux increases and then decreases between $\zeta = 0$ and $\zeta _{\perp }$ (figure~\ref{fig:lcs}, the third row). 
For $\zeta > 45^\circ$, dips in flux appear around an orbital longitude of $\pm 30^\circ$. These features are caused by the shadow cast by the ring onto the planet. 
The area of this shadow is governed by two key geometric factors. 
The first factor is the projected area of the ring relative to the starlight, which is proportional to $\sin\zeta$; thus, a higher obliquity enlarges the shadow and deepens the dip, as confirmed in figure~\ref{fig:lcs}. 
The second factor is the spatial extent of the shadow relative to the planet, controlled by the ratio of the ring outer radius to the planetary radius. As the obliquity increases further, the ring shadow gradually falls off (misses) the planet, which counteracts and eventually diminishes the dimming effect. Under the current geometry ($i = 45^\circ, \lambda = 0^\circ$), the ring shadow completely misses the planetary disk beyond orbital longitudes of approximately $\pm 45^\circ$, which explains why the width of the light curve dip is restricted to this interval. 
The timing and duration of this dimming event are determined by the ring's size and orientation. 
In practice, these small dips are pronounced for moderately large $\zeta $, depending on the other geometric parameters, and could hint at an inclined spin axis. 
Consequently, this characteristic dip serves not only as a diagnostic hallmark for the presence of an exoplanetary ring, but also as a constraint on the ring orientation.

In the case of thermal emission light curves, the emission of the ring behaves similarly to that in scattered light curves: it vanishes at $\zeta = \zeta_{\perp}$ ($\sim 90^\circ$ in this case) and increases to a maximum before decreasing as $\zeta$ varies from $0^\circ$ to $\zeta_{\perp}$. 
During this cycle, two different values of $\zeta$ can produce similar variability amplitudes. However, the detailed shapes of the light curves differ, providing a means of breaking this degeneracy.
Unlike the case of the scattered light, thermal emission of the ring does not completely vanish at $\zeta = 0$ (i.e., $\mu _0=0$), since the ring continues to absorb and re-radiate thermal energy from the host planet. 
For our nominal parameter set, this emission is smaller than the planetary flux blocked by the ring, resulting in a total flux that is approximately 2\% lower than that of a ringless planet. 
For larger $\zeta$, the ring is viewed more obliquely in this configuration ($\mu_1=\cos i\cos\zeta$ for $\lambda=0^\circ$) and obscures a larger part of the planetary disk, so that the total flux can fall below that of a ringless planet. 

\subsubsection{Dependence on $\tau$}
\label{sec:tau}

Increasing $\tau$ enhances the scattering by the ring, making the illuminated side brighter, while attenuating the transmitted light from the unilluminated side (equation~(\ref{eq:irad})). 
At the same time, the larger $\tau $ increases the temperature difference between the illuminated and unilluminated sides of the ring. 
Overall, these effects result in a more pronounced asymmetry both in scattered and thermal emission light curves (figure~\ref{fig:lcs}, the fourth row). 
In the scattered light curves, the effects saturate for large $\tau$, making the light curve insensitive to further increases in $\tau$. 
For thermal emission, a larger $\tau$ increases the fraction of the stellar radiation absorbed and re-emitted by the ring, which enhances the ring contribution and the overall brightness of the system within the range shown in figure~\ref{fig:lcs}. This increase does not continue indefinitely: once the ring becomes optically thick, it absorbs nearly all of the incident stellar radiation, and the emission escapes only from the layers near the surface. 

\subsubsection{Dependence on ring albedo $a_{\mathrm{r}}$}
\label{sec:albedo}

The ring particle albedo $a_{\mathrm{r}}$ affects the scattered and thermal emission light curves in opposite directions (figure~\ref{fig:lcs}, bottom row).
In scattered light, the ring radiance is proportional to $a_{\mathrm{r}}$ (equation~(\ref{eq:irad})), so a higher albedo makes the ring brighter and enhances the ring-induced features. 
With moderate to high albedo ($\sim 0.5$) expected for icy ring particles similar to those in Saturn's rings, the scattered light from the ring can be comparable to the planetary flux for our nominal parameter set ($\tau =1$ and Saturn-like ring area). Planets on warmer orbits, where the ice is unstable, may harbor rings composed of rocky particles with lower albedos ($\sim 0.1$). In such cases, the ring-induced peak is substantially reduced, making the shadowing effect the most prominent observational signature of the ring. 
In thermal emission, on the other hand, a lower albedo increases the absorbed stellar radiation, $(1-a_{\mathrm{r}})F_1$, and thus the ring temperature, approximately as $T\propto(1-a_{\mathrm{r}})^{1/4}$. 
As a result, for our nominal parameter set, the ring-induced change in the flux relative to that of the ringless planet is larger in thermal emission than in scattered light for $a_{\mathrm r}\lesssim0.4$, and substantially so for rocky particles ($a_{\mathrm r}\approx0.1$; figure~\ref{fig:lcs}, bottom row). 

\subsection{Detectability of ring signatures}
\label{sec:detect}

\subsubsection{Detectability Maps}
\label{sec:maps}

In this section, we assess the detectability of the ring using the diagnostics defined in section~\ref{sec:criteria}.

\begin{figure*}[h]
\begin{center}
    \includegraphics[width=1.9\columnwidth]{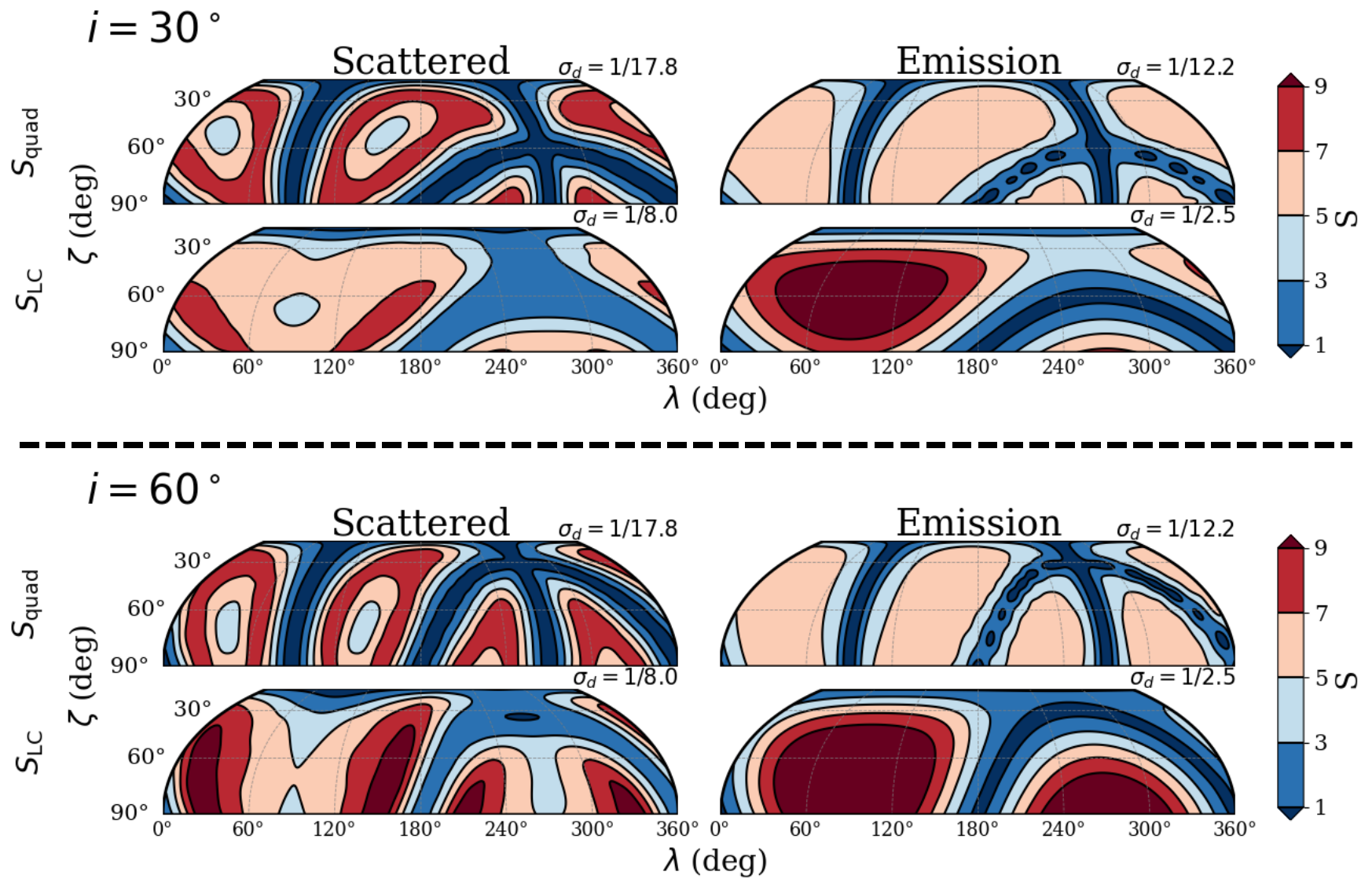}
\end{center}
\caption{
    Significance of the ring signal as a function of the spin orientation for $\tau=1$ and $a_{\mathrm{r}}=0.1$, shown in the Equal Earth projection with the spin azimuth $\lambda$ as the longitude and the obliquity $\zeta$ as the polar angle; the bottom and top edges correspond to $\zeta=90^\circ$ and $0^\circ$, respectively. The top and bottom blocks show $i=30^\circ$ and $i=60^\circ$ cases. Within each block, left and right columns show scattered light and thermal emission, and upper and lower rows show $S_{\mathrm{quad}}$ and $S_{\mathrm{LC}}$, respectively. Colors indicate the significance $S$, with contours at $S=1$, 3, 5, 7, and 9; we regard $S>5$ as a detection. The noise level $\sigma_d$ is chosen separately for each diagnostic and wavelength range (section~\ref{sec:criteria}), and the value of $1/\sigma_d$ is given at the upper right of each panel.
    }
\label{fig:map}
\end{figure*}
Figure~\ref{fig:map} shows maps of $S_{\mathrm{quad}}$ and $S_{\mathrm {LC}}$ over the $\zeta$--$\lambda$ plane for $i=30^\circ$ (upper panels) and $60^\circ$ (lower panels), assuming $\tau=1$. Each point on the map corresponds to a spin-axis orientation, with $\zeta$ and $\lambda$ representing the polar and the azimuthal angles, respectively. 
As explained in section~\ref{sec:criteria}, we adopt different observational noise levels for each combination of diagnostic and wavelength range (shown in each panel) such that the probability of obtaining $S > 5$ is 0.5 at $i=30^\circ$ for an isotropic distribution of spin-axis orientations, and use the same values for $i=60^\circ$. 
Because these maps are shown in the Equal Earth projection, an equal-area projection, this condition is equivalent to requiring the red and blue regions in figure~\ref{fig:map} to have equal areas for $i=30^\circ$. 
The colors are therefore meaningful only within each panel and should not be compared across panels. Instead, the corresponding values of $1/\sigma_d$ indicate the photometric precision required for ring detection. 
Full-orbit sampling reduces the required precision by a factor of $\approx 2$ in scattered light (from $1/\sigma_d=17.8$ to $8.0$) and $\approx5$ in thermal emission (from $12.2$ to $2.5$), compared with the two-epoch diagnostic. 
For our fiducial rocky ring ($a_{\rm r}=0.1$, $\tau=1$), rings are more readily detected in thermal emission than in scattered light at the same relative precision, as the ring emission at 10~$\mu$m is comparable to or larger than the planetary flux (figure~\ref{fig:lc}). 

The low-significance regions arise from three geometric configurations.

(1) Near the poles ($\zeta\approx0^\circ$; top edge): The ring is illuminated edge-on by the star at all orbital phases.

(2) Along the great circle $\zeta=\zeta_\perp$ given by equation~(\ref{eq:i_zeta_lambda}): the ring is viewed edge-on by the observer ($\mu_1\approx0$). This great circle represents the set of spin-axis directions perpendicular to the line of sight, and its tilt is set by $i$. At $\lambda=270^\circ$, $\zeta_\perp=90^\circ-i$, so that this low-significance band moves toward small obliquities as $i$ increases, as seen in the maps.

(3) For $S_{\mathrm{quad}}$, low-significance bands appear around $\lambda\approx90^\circ$ and $270^\circ$. Because $|\mu_0|=\sin\zeta\,|\cos\lambda|$ at the quadratures (equation~(\ref{eq:mu0})), the quadratures coincide with the equinoxes at these $\lambda$; the light curve then becomes symmetric about $\varphi=0^\circ$, resulting in $\Delta F_{\mathrm{quad}}\approx0$ (section~\ref{sec:lambda}). The widths of these bands depend on the amplitude of the quadrature asymmetry, which varies with the viewing geometry: $\mu_1=\cos(i-\zeta)$ at $\lambda=90^\circ$ and $\cos(i+\zeta)$ at $\lambda=270^\circ$ (equation~(\ref{eq:mu1})). The widths thus change with $i$ and differ between the two bands. 
$S_{\mathrm{LC}}$ in scattered light is also reduced around $\lambda\approx90^\circ$ and $270^\circ$, although much less strongly, as the nearly symmetric light curve about $\varphi=0^\circ$ can be confused with that of a ringless planet.

In scattered light, $S_{\mathrm{quad}}$ also exhibits low-significance islands within the regions bounded by these bands and the great circle $\zeta=\zeta_\perp$ (e.g., around $\lambda\approx150^\circ$ and $\zeta\approx45^\circ$ for $i=30^\circ$). 
At quadrature, $\Delta F_{\mathrm{quad}}$ is governed primarily by the reduction of the planetary flux caused by the ring, rather than by the ring brightness itself. The ring brightness differs between the two quadratures only through the difference between reflection and transmission at the same $|\mu_0|$, making this contribution relatively small.
Depending on the spin orientation, the dominant reduction of the planetary flux arises either from the ring shadow cast on the planet (e.g., around $\lambda\approx60^\circ$ and $120^\circ$) or from the ring occulting the planetary disk (around $\lambda\approx0^\circ$ and $180^\circ$).
In the transition region between these regimes, the ring shadow falls mainly on the far side of the planet, while the projected ring lies mostly in front of the unilluminated portion of the disk. Consequently, the observed planetary flux is nearly unchanged at both quadratures, leaving only the small contribution from the difference in ring brightness. This produces the low-significance islands seen in the maps.

In thermal emission, $S_{\mathrm{quad}}$ decreases much more slowly toward configurations (1) and (2) than in the other cases. Since $|\mu_0|$ is identical at the two quadratures, $\Delta F_{\mathrm{quad}}$ arises only from the brightness difference between the illuminated and unilluminated sides of the ring. This difference is set by the temperature contrast between the two sides, which increases as the stellar illumination becomes more grazing, because the stellar radiation is then absorbed closer to the illuminated surface. This compensates for the decrease in the absorbed stellar flux, so that the brightness difference depends only weakly on $|\mu_0|$ except very close to $\zeta=0^\circ$.

For $S_{\mathrm{LC}}$, the significance increases away from the poles (1) and decreases again toward the great circle $\zeta=\zeta_\perp$ (2), as discussed in section~\ref{sec:obliquity}. 
How high it rises in between depends on the coupling between the illumination and viewing geometries. 
The orbital variation of the ring brightness is driven by the variation in $|\mu_0|$, whose amplitude is $\sin\zeta$ (equation~(\ref{eq:mu0})), whereas its contribution to the observed flux scales with the area of the ring projected onto the sky, which increases with $|\mu_1|$. 
For a face-on orbit, $\mu_1=\cos\zeta$ (equation~(\ref{eq:mu1})), so that a ring with a large illumination variation is necessarily viewed nearly edge-on, and the two factors cannot be large at the same time.
For an inclined orbit, $\mu_1$ also depends on $\lambda$, and both factors can be large simultaneously (e.g., $\mu_1=\sin\zeta$ for $i=90^\circ$ and $\lambda=90^\circ$).
Accordingly, the regions of high $S_{\mathrm{LC}}$ extend to larger obliquities for $i=60^\circ$ than for $i=30^\circ$ (e.g., around $\lambda\approx150^\circ$ in figure~\ref{fig:map}).
This decoupling raises the detectability of inclined systems with large obliquities and thus affects the $i$-dependence of $P_{\mathrm{LC}}$ discussed in the next subsection.

\subsubsection{Detectability Dependence on Inclination $i$}
\label{sec:idep}

\begin{figure*}[h]
\begin{center}
    \includegraphics[width=1.8\columnwidth]{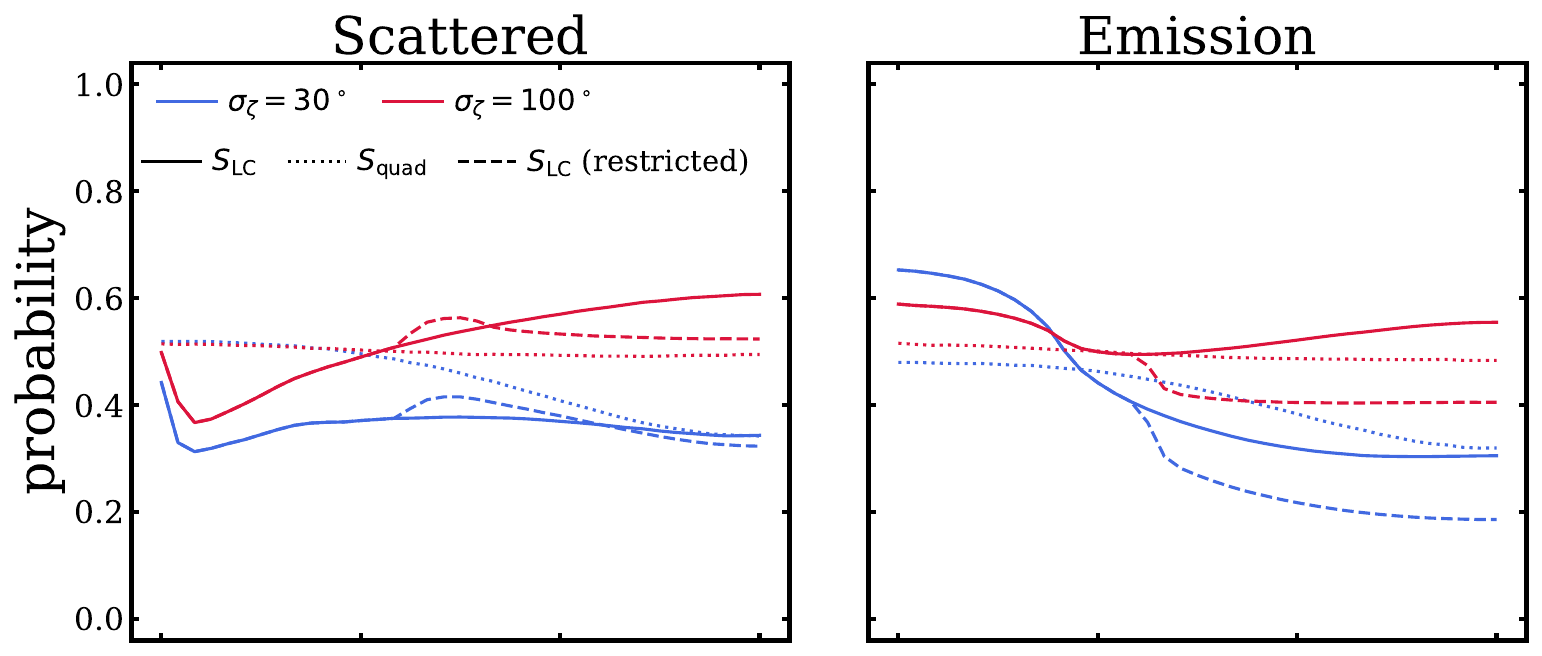}\\[2mm]
    \includegraphics[width=1.8\columnwidth]{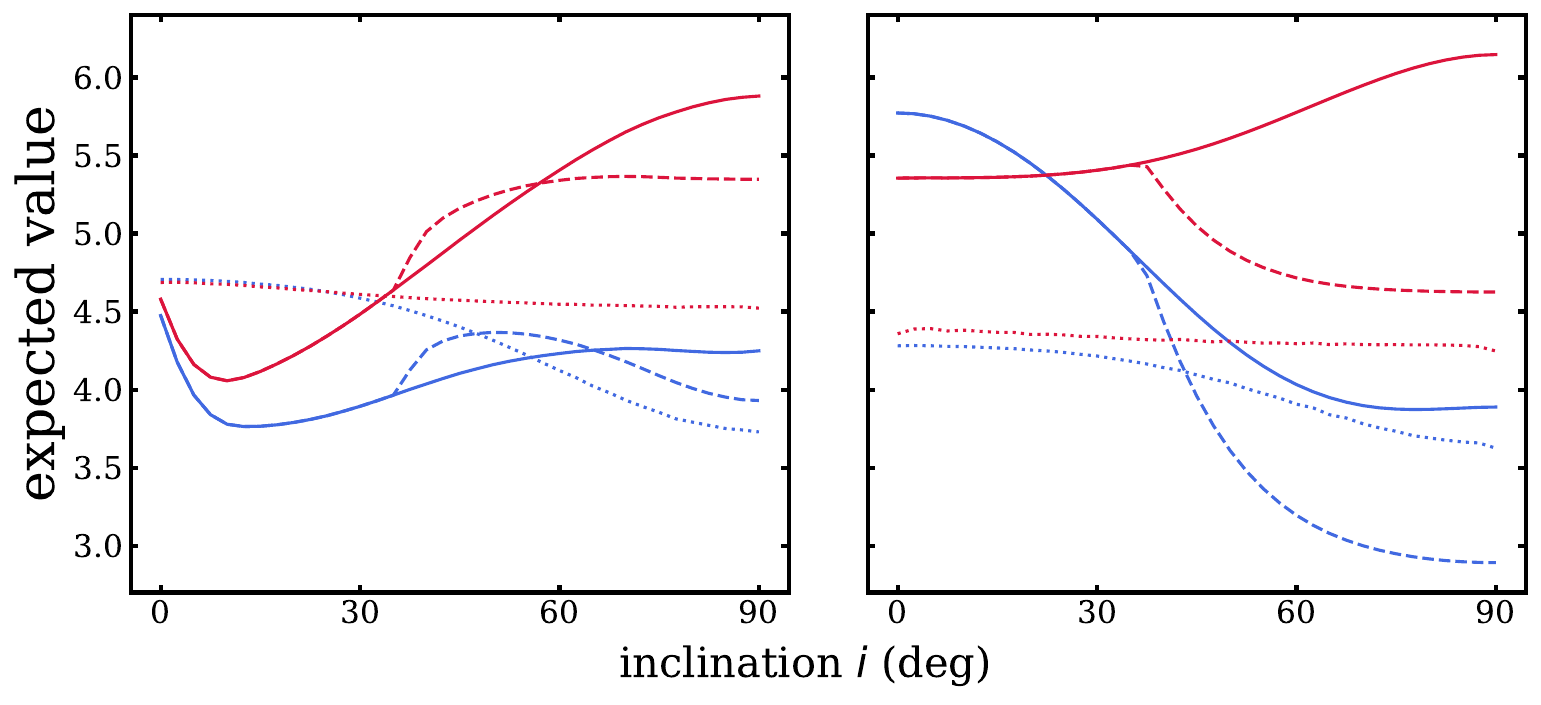}
\end{center}
\caption{  
Dependence of detection probabilities on orbital inclination $i$ for $\tau=1$ and $a_{\mathrm{r}}=0.1$. Top: detection probabilities, i.e., the probabilities of $S>5$. Bottom: expectation values of the significances over the prior distributions of $\zeta$ and $\lambda$. The left and right panels show scattered light and thermal emission, respectively. In each panel, solid and dotted lines indicate the quantities for $S_{\mathrm{LC}}$ ($P_{\mathrm{LC}}$ and $\langle S_{\mathrm{LC}}\rangle$) and for $S_{\mathrm{quad}}$ ($P_{\mathrm{quad}}$ and $\langle S_{\mathrm{quad}}\rangle$), respectively; the dashed lines show $P_{\mathrm{LC}}$ (top) and $\langle S_{\mathrm{LC}}\rangle$ (bottom) for the restricted sampling (section~\ref{sec:criteria}). Blue and red curves correspond to $\sigma_\zeta=30^\circ$ and $100^\circ$, respectively. The values of $\sigma_d$ are the same as in figure~\ref{fig:map} (section~\ref{sec:criteria}).} 
\label{fig:criteria}
\end{figure*}

The upper panels of figure~\ref{fig:criteria} show the $i$-dependence of the probabilities of detecting ring signatures, $P_{\mathrm{quad}}$ and $P_{\mathrm{LC}}$, marginalized over $\zeta $ and $\lambda $, while the lower panels show the expectation values of the detection significances. 
The blue and red lines represent different prior distributions of the spin--orbit alignment, with $\sigma_{\zeta} = 30^\circ$ and $100^\circ$, respectively. 
Because $\sigma_d$ is chosen so that the detection probability is $\approx0.5$ at $i=30^\circ$ for an isotropic spin distribution (section~\ref{sec:criteria}), 
the absolute values of the probabilities should not be compared between the panels or between the diagnostics. 

The $i$-dependence arises from several factors. 
The first, and perhaps most straightforward, factor is the projected area of the ring. The geometric configurations that yield small projected areas correspond to the low-significance bands around $\zeta _{\perp}$ in figure~\ref{fig:map}, and these bands move toward $\zeta = 0^{\circ }$ as $i$ increases. 
Thus, if the prior distribution of $\zeta$ is concentrated near $\zeta = 0^{\circ }$ (reflecting an intrinsic tendency toward spin--orbit alignment, represented here by the case of $\sigma _\zeta=30^{\circ }$), the detection probability decreases with increasing $i$. 
On the other hand, if the prior distribution of $\zeta$ is broader (represented by the case of $\sigma _\zeta=100^{\circ }$), this effect is substantially diluted: $P_{\mathrm{quad}}$ varies by less than 0.04 over $0^\circ\le i\le90^\circ$, and $P_{\mathrm{LC}}$ in thermal emission, after a dip of $\approx0.09$ around $i\approx30^\circ$--$40^\circ$, is similar for face-on and edge-on orbits. 

However, the $S_{\rm LC}$-based detectability, $P_{\rm LC}$, can sometimes increase with $i$. 
This is partly due to the increasing decoupling between the illumination and viewing geometries as $i$ increases, as discussed in section~\ref{sec:maps}. 
This effect is more pronounced for broader distributions of $\zeta$, as evidenced by the upward trends of the red solid lines ($\sigma _\zeta=100^{\circ }$). 

Another factor that contributes to the increase in $P_{\rm LC}$ with $i$, but only for scattered light, is the wider range of observable phase angles, $\alpha$, at larger $i$. 
Smaller phase angles enhance the brightness of the ring through the scattering phase function, $p(\alpha)$. 
This further enhances $P_{\rm LC}$ at larger $i$ for scattered light. 
This effect does not apply to $S_{\rm quad}$, because $\alpha$ is always $90^{\circ }$ at quadrature, regardless of $i$. 

A minor factor specific to thermal emission is that viewing the ring at grazing angles slightly enhances the brightness contrast between its illuminated and unilluminated sides (section~\ref{sec:incl}). 
For $\sigma _\zeta=30^{\circ }$, this effect partially offsets the decrease in detectability with increasing $i$ caused by the reduction in projected ring area.

In scattered light, $P_{\rm LC}$ also rises steeply toward $i=0^\circ$ for $i\lesssim5^\circ$. This is a consequence of the non-negativity constraint on the ringless fit, which prevents the fit from absorbing the orbital variation of the ring flux for nearly face-on orbits (section~\ref{sec:criteria}).

The dashed lines in figure~\ref{fig:criteria} show $P_{\mathrm{LC}}$ for the restricted sampling that accounts for the instrument's IWA (section~\ref{sec:criteria}). 
For $i > \arccos(0.8)\approx37^\circ$, the phases around the conjunctions ($\varphi \approx 0^\circ$ and $180^\circ$) become inaccessible, and the accessible epochs cluster around the quadratures; as $i$ approaches $90^\circ$, the information available to $S_{\rm LC}$ thus approaches that used by $S_{\rm quad}$, namely the brightness asymmetry between the two quadratures. In thermal emission, the restriction substantially lowers $P_{\rm LC}$ for $i \gtrsim 40^\circ$, consistent with the much larger difference in the required $\sigma_d$ between $S_{\rm quad}$ and $S_{\rm LC}$ in thermal emission than in scattered light (figure~\ref{fig:map}). In scattered light, by contrast, the restriction changes $P_{\rm LC}$ by less than $\approx0.04$ for $i\lesssim60^\circ$; it even raises $P_{\rm LC}$ slightly at $i\approx40^\circ$--$45^\circ$ for both priors, and up to $i\approx60^\circ$ for $\sigma_\zeta=30^\circ$, while the reduction remains $\lesssim0.09$ for nearly edge-on orbits. 
This is mainly because, in scattered light, the deviation of the ringed light curve from the best-fit ringless phase curve is largest at intermediate orbital longitudes ($|\varphi|\approx40^\circ$--$70^\circ$), most of which remain accessible. The excluded phases near the conjunctions mainly constrain the amplitude and offset of the ringless model, but placing all ten epochs at the accessible phases largely compensates for their loss.

The bottom panels of figure~\ref{fig:criteria} show the expectation values of the significances.
They generally follow the trends of the corresponding detection probabilities, indicating that the overall conclusions regarding the $i$-dependence of the detectability are not sensitive to how we quantify it.

\section{Discussion}
\label{sec:discussion}

\subsection{Biases in ringless fits to ringed planets}
\label{ss:dis_bias}

While identifying rings around exoplanets is essential for investigating their occurrence rate and properties, it is also important for accurately inferring planetary properties from observed light curves. 
If the observations of a ringed planet were interpreted using a ringless model, the ring could bias the inferred planetary radius, albedo, or brightness temperature. 

Our results demonstrate that there are geometric configurations where the presence of a ring may be difficult to identify even with full orbital phase coverage. 
One example is the case of $\zeta = 0^{\circ }$ observed in thermal emission. 
The ring is heated by the host planet while blocking some of the planetary flux, changing the total flux without introducing significant orbital variation. 
While our nominal case resulted in the $\approx2\%$  reduction in the total flux (third row of figure~\ref{fig:lcs}), it could rather enhance the flux if the planet emits substantial internal heat. 
Similarly, the ring can also reduce or increase the total flux through shadowing or scattering by the ring particles; if the ring is overlooked, such effects may bias the inferred planetary properties. 
Among the light curves in figure~\ref{fig:lcs} for which both $S_\mathrm{quad}$ and $S_\mathrm{LC}$ fall below 5 at the precision adopted in figure~\ref{fig:map}, the orbit-averaged flux differs from that of the corresponding ringless planet by a factor of 0.65--1.16 in scattered light and 0.98--2.16 in thermal emission. 
Combining infrared observations with scattered light observations would help constrain the contribution from rings and mitigate such biases.

It is also worth noting that these uncertainties in modeling planetary light curves could lead to biases in the inferred orbital parameters if the light curves are used jointly with other observations to improve the precision of orbital parameter estimation \citep{Molina2026}. 
Determining the orbital parameters independently of the planetary light curves could avoid this risk. 

\subsection{Constraining ring parameters}
\label{ss:dis_parameter_estimate}

Once the presence of exorings is inferred, the next step would be to constrain the ring system parameters. 
The dependence of the light curves on various system parameters as illustrated in figure~\ref{fig:lcs} suggests the possibility of constraining these parameters from precision photometric data. 
Among these parameters, planetary obliquity is particularly intriguing, as it is expected to serve as a tracer of the system's dynamical history, carrying signatures of past collisions \citep{Safronov1969, Li2021}, gravitational interactions \citep{Hong2021}, or secular resonances \citep{Suar2025}. 
However, as the third row of figure~\ref{fig:lcs} indicates, the scattered light curves for different $\zeta$ can be similar, differing only slightly due to phase function effects or shadows. 
Breaking this degeneracy may require high-precision, densely sampled photometry. 

Additionally, scattered light curves become insensitive to $\tau $ for $\tau \gtrsim 3$ (comparable to the densest parts of Saturn's B ring; \citealt{Colwell2007}). 
Constraining $\tau$ is important for understanding the stability and origin of the ring. 
Thermal emission may help resolve this degeneracy, because the thermal emission light curves continue to change with $\tau$ at least up to $\tau=5$ (fourth row of figure~\ref{fig:lcs}). 

The ring particle albedo can also be constrained by combining the two wavelength ranges.
In scattered light alone, $a_{\mathrm{r}}$ is degenerate with the size and optical depth of the ring, because a brighter ring can be mimicked by a larger or more opaque ring of darker particles. In thermal emission, however, a higher albedo makes the ring fainter (section~\ref{sec:albedo}), whereas a larger or more opaque ring makes it brighter in both wavelength ranges.
The ratio between the scattered and thermal ring signals therefore depends strongly on $a_{\mathrm{r}}$, and simultaneous modeling of the two light curves can break this degeneracy, in analogy to the radiometric determination of the sizes and albedos of asteroids from visible and thermal infrared fluxes \citep[e.g.,][]{Harris1998}. Since the albedo reflects the composition of the ring particles, such a constraint would help distinguish icy rings from rocky rings, providing a clue to the origin of the ring.

\subsection{Validity and limitations}
\label{sec:limitations}

In developing our model, we made several simplifying assumptions to ensure computational tractability. 
Here, we highlight a few key assumptions and discuss their potential impacts:

\subsubsection{Planet model}
\label{sss:lim_planet}

We adopted a simplified planet model for both scattered light and thermal emission light curves, neglecting variability associated with planetary rotation (diurnal variability) and seasonal changes over its orbit. 
Rotational variability, caused by, for example, longitudinal variations in cloud cover, would be averaged out if the exposure time of each observation is comparable to or longer than the planetary rotation period. 
Seasonal variations, on the other hand, could affect the light curves on orbital timescales and are discussed below. 

The scattered light curve of a planet over its orbit is modulated by the changing illumination and viewing geometry combined with the spatial variations in the planetary albedo \citep[][and references therein]{CowanFujii2018}. 
Although the disk-integrated reflectance of Saturn exhibits only minor temporal variations \citep[a few percent;][]{Wang+2024}, the local reflectivities of Jupiter and Saturn can differ by tens of percent across their disks, with particularly pronounced contrasts between the equatorial and polar regions \citep{Mendikoa+2017}. 
As the relative contributions of different latitudes to the observed scattered light change over an orbit, the apparent albedo can vary even if the local albedo distribution remains constant. 
Seasonal variations in thermal emission, on the other hand, are primarily driven by changes in photospheric temperatures. 
For Saturn, seasonal variations in brightness temperature of $\sim 10$~K have been observed in the upper troposphere at high latitudes \citep{Blake+2023}. 
At 10~$\mu$m, the flux of a planet with $T_\mathrm{p}=255$~K changes by $\approx2.2\%$ per kelvin, so that a difference of $\approx26$~K in the disk-averaged brightness temperature between the two quadratures would by itself yield $S_{\mathrm{quad}}=5$ at the precision adopted in figure~\ref{fig:map}.

These seasonal effects could introduce additional modulations into the planetary orbital light curves, potentially mimicking the signatures of planetary rings. 
It is thus important to distinguish the contributions from the planet and the ring. 
One possible approach is to exploit the wavelength dependence of the light curves. 
The relative contribution from the ring can become significant at wavelengths where atmospheric absorption reduces the planetary flux, potentially helping distinguish the two components. 
A joint analysis of multiwavelength light curves to constrain ring parameters is left for future work. 

Our thermal results also assume a planet without internal heat, whose temperature is equal to the equilibrium temperature ($T_\mathrm{p}=255$~K). 
Planets with substantial internal heat would be more luminous, whereas the ring temperature may still be controlled primarily by stellar heating. 
Such contrast is particularly pronounced if the observations are conducted in the Wien regime, where the brightness is highly sensitive to the temperature. 
For such systems, the ring signal relative to the planetary flux, and thus the detectability of ring signatures in thermal emission, would be substantially reduced. 

\subsubsection{Ring scattered light model}
\label{sec:lim_scat}

\vspace{0.5\baselineskip}

\paragraph*{Single-scattering approximation}

We assumed single scattering for the optical light curve, whereas light traversing a real, dense ring undergoes multiple scattering events among particles. 
While multiple scattering is less important for the rocky, low-albedo rings assumed here, it may have to be taken into account for icy, high-albedo rings. 
Incorporating doubly scattered light would effectively increase the transmitted light.
In the comparison with the ray-tracing model of \citet{Dyudina2005}, which includes multiple scattering, our model yields a fainter ring, particularly at large phase angles (appendix~\ref{sec:app_dyu}). This is likely due in part to multiple scattering in the optically thick, bright B ring. 
Multiple scattering also weakens the $\alpha $-dependence of the scattering, which may affect the $i$-dependence of $P_{\rm LC}$ in scattered light (see below).

\paragraph*{Phase function of ring particles}

We modeled the ring particles as Lambert spheres, whereas the phase function of real ring particles depends on their surface properties; for example, the ring reflectivity in the model of \citet{Dyudina2005} increases again toward large phase angles (their figure 2), which is not captured by our model (section~\ref{sec:scat}; appendix~\ref{sec:app_dyu}). 
For the two-epoch diagnostic, the phase angle at the quadratures is $90^\circ$ for any $i$, so that the phase function affects only the ring term of $\Delta F_{\mathrm{quad}}$ through $p(90^\circ)$, which is generally smaller than the dimming of the planet by the ring's shadow and occultation. 
For the full-orbit diagnostic, the scattering phase function affects the $i$-dependence of $S_{\rm LC}$. 
We confirmed that $P_{\rm LC}$ decreases with $i$ if an isotropic phase function is used instead of equation~(\ref{eq:p}) (not shown). 
Conversely, phase functions that increase more steeply toward small phase angles, such as that of Saturn's rings (\citealt{Dyudina2005}, their figure 2), would favor inclined systems even more. 

\subsubsection{Ring thermal emission model}
\label{sec:thermal_limit}

\vspace{0.5\baselineskip}

\paragraph*{Assumption of isothermal ring particles}

We assumed that ring particles have uniform surface temperatures.
As discussed in section~\ref{sec:thermal}, this is a crude approximation for ring particles with $R_{\mathrm r} \gtrsim 1$~cm, which may develop surface temperature gradients, with the highest temperature occurring near the substellar point but shifted due to thermal inertia (large $\Theta$).
Such temperature gradients may enhance thermal emission from the illuminated side of the ring while reducing it from the unilluminated side, thereby increasing the asymmetry of the thermal emission light curves.
If this is the case, we expect the detectability estimates presented in section~\ref{sec:results} to be conservative, at least for the two-epoch diagnostic.
A quantitative assessment of the effects of these temperature gradients is left for future work.

\paragraph*{Eddington approximation}

\begin{figure}[h]
\begin{center}
    \includegraphics[width=0.99\columnwidth]{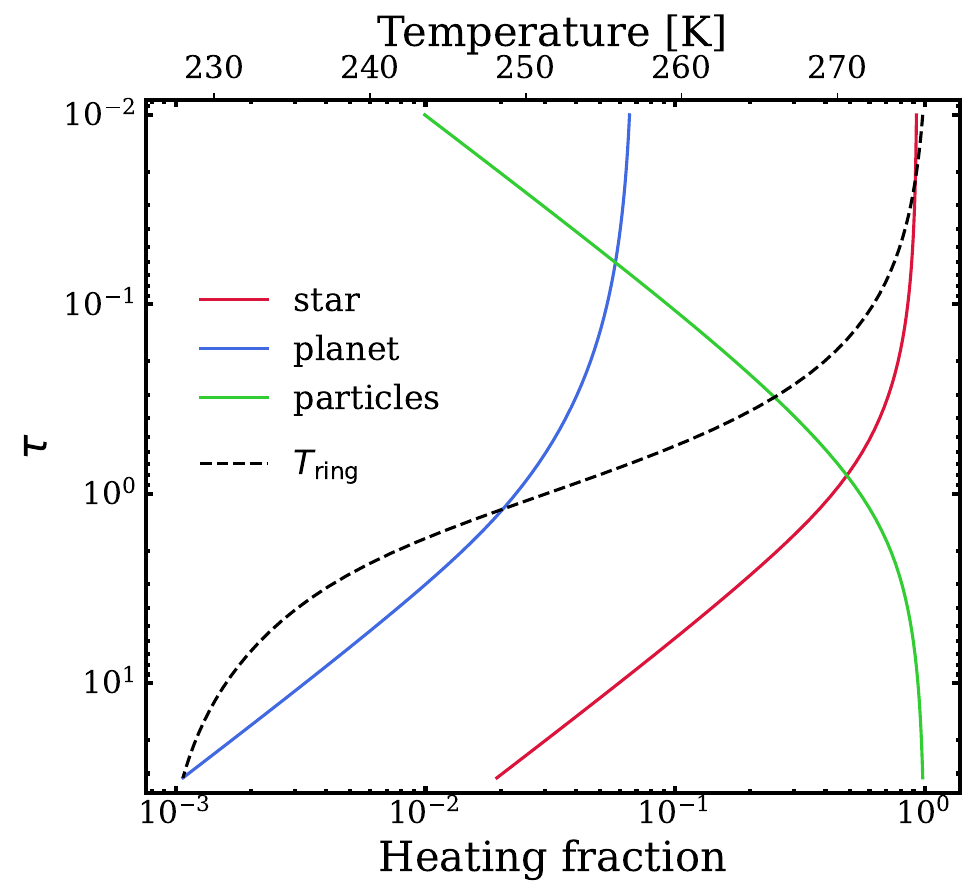}
\end{center}
\caption{
Fractional contributions of the three heating terms on the right-hand side of equation~(\ref{eq:thermal_equilibrium}) to the total heating, i.e., each term divided by the left-hand side, $4\sigma T^4$, as functions of the ring optical depth $\tau$ (vertical axis). Red, blue and green lines indicate the stellar heating, $(1-a_{\mathrm{r}})F_1\exp(-\tau'/\mu_0)$, the planetary heating, $F_2(\tau')$, and the diffuse heating by the ring particles, $4\pi J_{\mathrm {ring}}(\tau')$, respectively; their values are read on the lower horizontal axis. Each term is averaged over $\tau'$ and over the ring. The black dashed line shows the temperature of the ring particles, $T(\tau')$ (equation~(\ref{eq:T})), averaged in the same way, and is read on the upper horizontal axis. The geometric and physical parameters are the same as those in figure~\ref{fig:lc} ($\zeta=30^\circ$, $i=45^\circ$, $\lambda=0^\circ$; section~\ref{sec:key_therm}), and the orbital longitude is $\varphi=45^\circ$, which gives $|\mu_0|\approx0.35$ (equation~(\ref{eq:mu0})).}
\label{fig:frac}
\end{figure}

We also adopted the Eddington approximation, which assumes that the diffuse field is nearly isotropic. This approximation describes the temperature well in optically thick regions but becomes less accurate in optically thin regions and near the surfaces of the ring. 
The impact of this approximation on the temperature depends on the contribution of the diffuse field to the heating. 
figure~\ref{fig:frac} shows the contribution of each heating term for the fiducial thermal model in section~\ref{sec:key_therm}. For optically thin rings ($\tau\ll1$), the direct heating by the star and the planet dominates, and the diffuse heating contributes only a fraction of order $\tau$; errors in $J_{\mathrm {ring}}$ therefore have little effect on the temperature. As $\tau$ increases, the diffuse heating becomes comparable to the stellar heating at $\tau\sim1$ and dominates for larger $\tau$. Its contribution relative to the direct heating continues to increase with $\tau$, because the direct heating is confined to layers of optical depth $\sim\mu_0$ near the surfaces, whereas the diffuse field heats the entire slab. 
For the fiducial parameters of figure~\ref{fig:lc}, a comparison with the exact gray solution for the same external heating shows that the Eddington approximation underestimates the 10-$\mu$m intensity of the illuminated face by 16\%--19\% for $\tau = 0.3$--$1$ and by 11\%--14\% for $\tau =3$--$10$, because the emergent radiation originates near the surfaces, where the diffuse field is anisotropic even in an optically thick ring. Our thermal ring fluxes are therefore underestimated by $\approx10$\%--20\% (by less on the unilluminated face of optically thick rings), so that the significances in thermal emission are conservative by a similar fraction.

\section{Summary and conclusions}
\label{sec:summary}

The presence of Saturn-like rings around exoplanets imprints distinctive signatures on light curves. 
Future direct-imaging projects will provide opportunities to study the occurrence rate and the properties of exorings, giving clues to the formation and evolution processes of exoplanets. 
Motivated by this prospect, we developed semi-analytical light curve models for ringed exoplanets in both scattered light and thermal emission domains, and systematically surveyed the effects of ring and geometric parameters on the light curve characteristics. 

For scattered light, we improved the previous model of \citet{Arnold2004} by adjusting the scattering phase function of ring particles. 
When the planet and the ring parameters are set to those of Saturn, our light curve reproduces the main features of that of the ray-tracing model of \citet{Dyudina2005}, including the timing of the ring-induced maximum and of the transition to dimming, whereas the ring is fainter and its shadow is deeper than in their model, likely owing to the single-scattering approximation and the lack of the enhanced reflectivity at large phase angles (appendix~\ref{sec:app_dyu}). 
Our light curves show characteristic ring-induced maxima and minima qualitatively consistent with previous works. 
Compared to the previous model, our scattering phase function of ring particles tends to shift the ring-induced light-curve maxima toward superior conjunction. 
The contribution of the ring to the total flux can be comparable to that of the host planet in scattered light when $a_{\rm r}\sim0.5$, as expected for icy ring particles, although the exact contribution depends on the other ring parameters. 
When $a_{\rm r}\sim0.1$, as expected for rocky ring particles, the dominant signature of the ring may be the shadow it casts on the planet.

Our thermal emission model of ringed exoplanets is based on the approximate temperature structure of the ring obtained under several simplifying assumptions and explicitly accounts for the dependence on the system parameters. 
Despite these idealizations, the model provides a reasonable approximation to the temperatures of the illuminated and unilluminated sides of Saturn's rings observed by Cassini/CIRS \citep{Leyrat2008}. 
Depending on the geometric and ring parameters, thermal emission from the ring can dominate the planetary thermal emission. 
For mature giant planets with rocky rings ($a_{\rm r}\sim 0.1$), the relative contribution of the ring to the total flux is generally larger in thermal emission than in scattered light.

We also evaluated how the detectability of ring signatures depends on the geometric parameters. We considered two diagnostics: the flux difference between the two quadratures, and a $\chi^2$ test against the best-fit ringless model with ten epochs over the orbit. 
While the former is observationally less demanding, the latter is expected to be sensitive to a broader range of parameters. 
Full-orbit sampling reduces the required photometric precision by a factor of $\approx2$ in scattered light and $\approx5$ in thermal emission compared with two epochs. 
At the same precision relative to the planetary flux in each band, ring signatures around mature, temperate planets with low-albedo rocky rings are more readily detected in thermal emission than in scattered light. 
We find that the $i$-dependence of the detection probability marginalized over spin orientation depends on the assumed prior distribution of $\zeta$: for a broad distribution ($\sigma_\zeta=100^\circ$), the detection probabilities vary by less than $\approx0.1$ over $0^\circ\le i\le90^\circ$, except that full-orbit sampling in scattered light favors edge-on orbits, whereas for spins preferentially aligned with the orbital normal ($\sigma_\zeta=30^\circ$), the detection probability decreases from face-on to edge-on orbits by a factor of up to $\approx2$, except for full-orbit sampling in scattered light. 
This is the combined result of several factors, including the projected area of the ring, the stellar illumination geometry, and the phase-angle dependence of scattering. 
Such $i$-dependence of detection probabilities may be used to prioritize targets for ring searches when many targets are available, as expected in the HWO era. 

Our models will be useful for interpreting the orbital light curves of giant planets such as $\epsilon$ Eridani b and $\upsilon$ Andromedae d, which are planned targets of reflected light observations with the Roman Coronagraph \citep{Wolff+2026}, once sufficient orbital phase coverage accumulates. In the longer term, the higher sensitivity and smaller inner working angle expected for HWO would expand the range of planetary systems in which rings can be searched for and may allow tighter constraints on ring parameters, including the planetary obliquity, which could provide clues to planetary formation and dynamical evolution. 
In particular, our model suggests that moderately large obliquities $\zeta \gtrsim 45^{\circ }$ exhibit subtle but characteristic patterns in their light curves, which may be discernible with high-cadence, high-precision observations. 
Combining reflected light observations with thermal emission observations from facilities such as ELTs or LIFE could also help constrain the ring composition through its albedo, as well as other ring parameters, and will be important for the first secure detection of exoplanetary rings.

\begin{ack}
This work was partially supported by Summer Student Program (2023) National Astronomical Observatory of Japan and The Graduate University for Advanced Studies, SOKENDAI. 
The authors used ChatGPT (OpenAI, GPT-6.2) and Claude (Anthropic, Claude Opus 5.5) to improve the clarity and readability of the manuscript, check the validity of the numerical results, and assist with literature review. 
All AI-assisted outputs were critically evaluated and independently verified by the authors, who take full responsibility for the content of the manuscript.
\end{ack}

\bibliographystyle{apj}
\bibliography{bibtex_ring}

\appendix %%%%%%%%%%%%%%%%%%%%%%%%%%%%%%%%%%%%%%%%%%%%%%%%%%%%%%%%

\section{Comparison with a ray-tracing model}
\label{sec:app_dyu}

To examine how well the simplified treatment of ring scattering adopted in this study (section~\ref{sec:scat}) reproduces more detailed calculations, we compare our scattered light curve with that computed by \citet{Dyudina2005} using a ray-tracing model. 
Their model differs from ours in two respects.
First, it follows multiple scattering within the ring, whereas we adopt the single-scattering approximation (equation~(\ref{eq:irad})). 
Second, its ring reflectivity, computed by ray tracing for macroscopic particles with the optical-depth and albedo profiles of \citet{Dones1993} and consistent with the Voyager photometry, increases more steeply toward small phase angles than that of a Lambert sphere (equation~(\ref{eq:p})) and increases again toward large phase angles (their figure 2); the values at $\alpha>150^\circ$ are extrapolated (their section 4.1).
We use our model without any modification other than setting the planet and the ring to match their model of Saturn as closely as possible, so that the comparison tests the model actually used in the main analysis. 
For reference, we also show the light curve computed with the isotropic phase function, $p(\alpha)=1/(4\pi)$, assumed by \citet{Arnold2004}, with all other settings unchanged.

We describe the planet with the Barkstrom law with the coefficients for the red filter given in Table 2 of \citet{Dyudina2005}.
The ring consists of four components, the C ring (1.24--1.53~$R_\mathrm{p}$), the B ring (1.53--1.95~$R_\mathrm{p}$), the Cassini Division (1.95--2.03~$R_\mathrm{p}$), and the A ring (2.03--2.27~$R_\mathrm{p}$), with normal optical depths of 0.1, 2.0, 0.1, and 0.5 \citep{Colwell2009} and particle Bond albedos $a_\mathrm{r}$ of 0.2, 0.56, 0.2, and 0.56 \citep{Cuzzi2009}, respectively. 
The geometry is that of figure 8 of \citet{Dyudina2005}. 
Their inclination $i$ and ring obliquity $\varepsilon$ correspond to our $i$ and $\zeta$, and their orbital angle $\Theta$ corresponds to our $\varphi$: both vanish at superior conjunction and increase in the direction of the orbital motion. 
We set $i=55^\circ$ and $\zeta=27^\circ$. 
Their azimuth of the observer relative to the rings, $\omega_\mathrm{r}$, corresponds to our $\lambda$: both measure the azimuth between the observer and the line of nodes of the ring plane on the orbital plane, where the ring is illuminated edge-on ($\varphi=\lambda$ and $\lambda-180^\circ$; equation~(\ref{eq:mu0})), and both are positive when the ring normal is tilted toward the observer (equation~(\ref{eq:mu1})). 
Although $\omega_\mathrm{r}=25^\circ$ is quoted for their figure 8, the images of the planet shown in the same figure indicate a smaller value: the apparent axis ratio of the ring, which equals $|\mu_1|$, is 0.52--0.54 at the orbital positions where it can be measured, compared with $|\mu_1|=0.67$ for $\lambda=25^\circ$ and 0.54 for $\lambda=5^\circ$. 
The shadows cast by the ring on the planet and the ring illumination seen in their images are also reproduced with $\lambda=5^\circ$ but not with $\lambda=25^\circ$. 
We therefore adopt $\lambda=5^\circ$. 
Their light curve supports this choice: the ring contribution vanishes near $\Theta\approx-180^\circ$ to $-175^\circ$, and the ring-induced brightening turns into dimming near $\Theta\approx0^\circ$, as expected for $\lambda\approx5^\circ$ (equations~(\ref{eq:mu0}) and (\ref{eq:mu1})), whereas $\lambda=25^\circ$ would shift these features to $\Theta\approx-155^\circ$ and $\approx+20^\circ$. 

\begin{figure}[h]
\begin{center}
    \includegraphics[width=0.99\columnwidth]{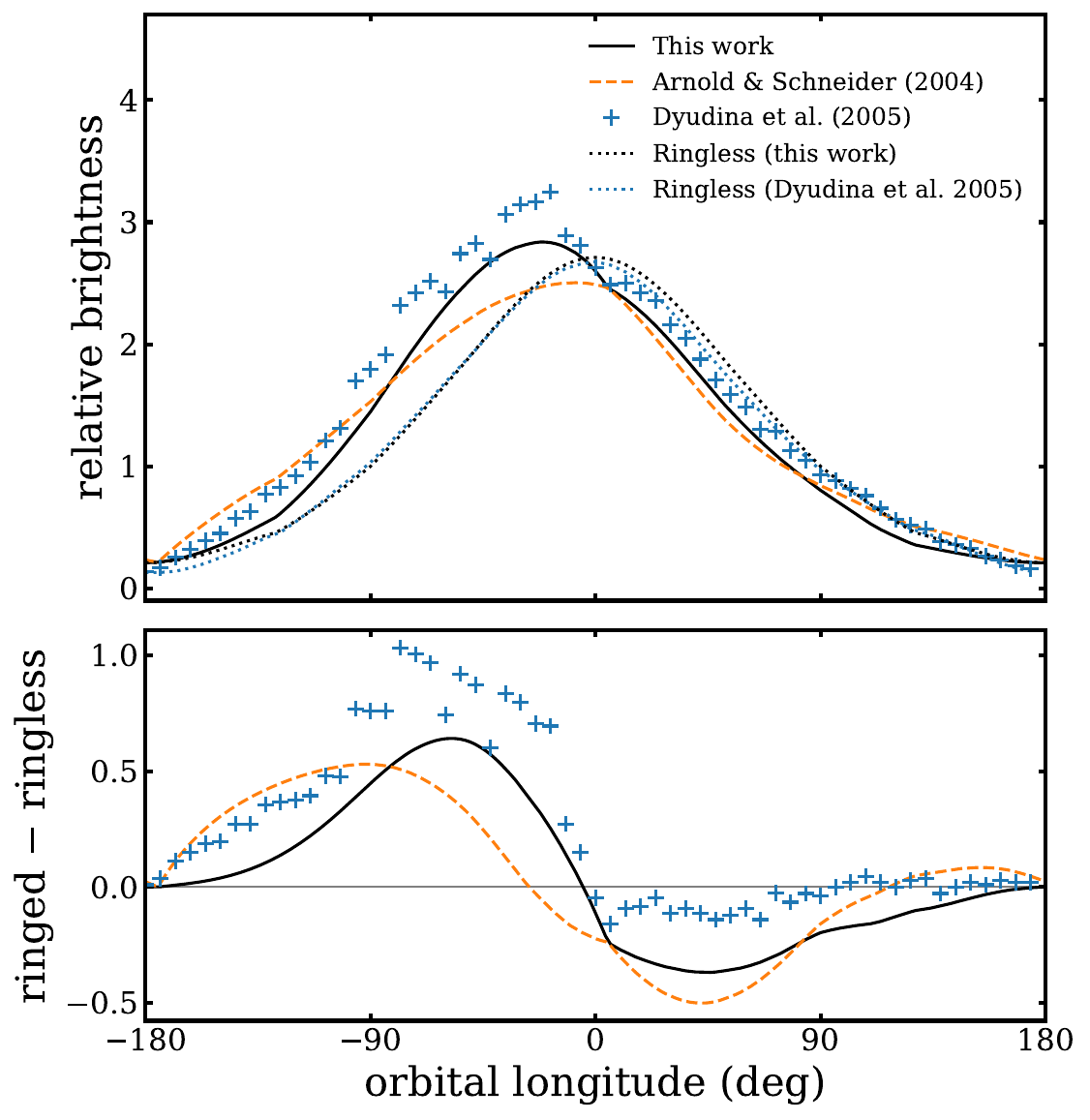}
\end{center}
\caption{
Scattered light curves of a Saturn-like ringed planet in the geometry of figure 8 of \citet{Dyudina2005} ($\zeta=27^\circ$, $i=55^\circ$, $\lambda=5^\circ$; see appendix~\ref{sec:app_dyu} for the choice of $\lambda$), with the planet and the ring modeled after Saturn (appendix~\ref{sec:app_dyu}). \textit{Top}: flux normalized by that of the ringless planet at quadrature. The black solid line shows our model (Lambert-sphere phase function, equation~(\ref{eq:p})), the orange dashed line shows the same model with the isotropic phase function of \citet{Arnold2004}, and the plus signs show the ray-tracing result of \citet{Dyudina2005}, digitized from their figure 8 and normalized by their ringless planet at quadrature. The black and blue dotted lines show our ringless planet and that of \citet{Dyudina2005}, respectively. \textit{Bottom}: difference between the ringed and ringless fluxes in the same units as the top panel, i.e., the flux added (positive) and removed (negative) by the ring, each computed with the corresponding model.
}
\label{fig:dyu}
\end{figure}

The light curve of \citet{Dyudina2005} was digitized with the Python package PyMuPDF (version 1.24.11)\footnote{$\langle$\url{https://pymupdf.readthedocs.io/}$\rangle$.}, which extracts the coordinates of the plotted symbols and lines directly from the vector graphics of their figure 8 in the PDF file of the published article. 
Figure~\ref{fig:dyu} compares the light curves normalized by the flux of the ringless planet at quadrature; in this normalization, the ringless light curves of the two models (dotted lines) agree closely except near inferior conjunction. 
Our model reproduces the main features of their ringed light curve: the enhancement of the total flux before superior conjunction, including the phase of its maximum; the transition from brightening to dimming by the ring near superior conjunction; and the dimming after superior conjunction caused by the ring's shadow and occultation, although its depth differs (see below). 
With the isotropic phase function, in contrast, the maximum is lower and closer to superior conjunction, and the transition to dimming occurs too early. 
This is because the isotropic phase function does not enhance scattering at small phase angles, where both equation~(\ref{eq:p}) and the ring reflectivity of \citet{Dyudina2005} increase (section~\ref{sec:key_scat}; their figure~2).

On the other hand, the ring in our model is fainter than in their model: the ring-induced excess flux at $-180^\circ<\varphi<0^\circ$ (from inferior to superior conjunction) is about half of theirs, and the relative difference is largest at large phase angles ($\varphi<-90^\circ$, i.e., $90^\circ<\alpha\le145^\circ$ in this geometry). 
This difference is likely due to the higher reflectivity of their model ring at these phase angles, where the scattering by a Lambert sphere decreases steeply (their figure 2; equation~(\ref{eq:p})), and to multiple scattering in the optically thick and bright B ring. 
The isotropic phase function happens to give a ring brightness similar to theirs at these phases, but it fails to reproduce the features near superior conjunction described above. 
Multiple scattering also contributes diffusely transmitted and scattered light from the ring after superior conjunction, which makes the dimming shallower in their model than in ours. 
\citet{Dyudina2005} estimated that the reflectivity of their model ring may be in error by as much as 50\%, and that the coarse grid of their tabulated ring reflection introduces noise usually below 30\% of the ring's luminosity (their section 4.1), which appears as the scatter of the points in their figure 8. 
The difference in ring brightness is therefore comparable to the uncertainty of their model. 
Both effects that are missing in our model become less important for the dark, rocky ring particles ($a_\mathrm{r}=0.1$) considered in the main analysis: multiple scattering is weaker for low-albedo particles, and the enhanced reflectivity at large phase angles, if it arises from doubly scattered light, would also be suppressed (section~\ref{sec:scat}).

\section{Evaluation of the planetary irradiation}
\label{sec:app_F2}

Here we describe how we evaluate the planetary irradiation $F_2(\tau')$ in equation~(\ref{eq:F2}).
Consider a ring particle at a radial distance $r$ from the planetary center and at an optical depth $\tau'$. Because the ring is geometrically thin, both the particle and the planetary center lie in the ring plane. As seen from the particle, the planetary disk subtends a cone around the direction toward the planetary center, with a half-opening angle of
\begin{equation}
\theta_{\mathrm{p}} = \arcsin\left(\frac{R_\mathrm{p}}{r}\right),
\end{equation}
i.e., the angle between the directions toward the planetary limb and toward the planetary center.

We specify the direction from which a ray of planetary radiation arrives by its angular distance $\delta$ ($0\le\delta\le\theta_{\mathrm{p}}$) measured from the direction toward the planetary center and by an azimuthal angle $\psi$ around that direction. With $\boldsymbol{e}_c$ the unit vector toward the planetary center, $\boldsymbol{e}_z$ the unit normal of the ring plane pointing toward its illuminated side, and $\boldsymbol{e}_\parallel = \boldsymbol{e}_z \times \boldsymbol{e}_c$, the direction is 
\begin{equation}
\boldsymbol{n} = \cos\delta\,\boldsymbol{e}_c + \sin\delta\left(\cos\psi\,\boldsymbol{e}_\parallel + \sin\psi\,\boldsymbol{e}_z\right),
\end{equation}
i.e., $\psi$ is measured from the ring plane ($\boldsymbol{e}_\parallel$) toward $\boldsymbol{e}_z$. The direction cosine with respect to the ring normal and the solid angle element are then
\begin{equation}
\mu = \boldsymbol{n}\cdot\boldsymbol{e}_z = \sin\delta\sin\psi, \qquad d\Omega = \sin\delta\, d\delta\, d\psi.
\end{equation}
Rays from the northern part of the planetary disk, on the illuminated side of the ring plane ($\mu>0$), correspond to $0\le\psi\le\pi$, and those from the southern part ($\mu<0$) to $\pi\le\psi\le2\pi$. Consistently with the plane-parallel treatment of the spatially uniform ring assumed in this study, a ray arriving from the illuminated side is attenuated by $\exp(-\tau'/|\mu|)$ before reaching the particle, and a ray from the other side by $\exp[-(\tau-\tau')/|\mu|]$. equation~(\ref{eq:F2}) is therefore written as
\begin{align}
F_2(\tau') = \frac{\sigma T_\mathrm{p}^4}{\pi} &\left[ \int_0^{\pi} d\psi \int_0^{\theta_{\mathrm{p}}} \exp\left(-\frac{\tau'}{\sin\delta\sin\psi}\right) \sin\delta\, d\delta \right.\notag\\
&\left. + \int_{\pi}^{2\pi} d\psi \int_0^{\theta_{\mathrm{p}}} \exp\left(-\frac{\tau-\tau'}{\sin\delta\,|\sin\psi|}\right) \sin\delta\, d\delta \right].
\end{align}
Radiation arriving at grazing angles ($\mu\to0$) is strongly attenuated and contributes little except near the surfaces of the ring. Because the planetary disk is symmetric with respect to the ring plane, the second integral is identical to the first with $\tau'$ replaced by $\tau-\tau'$, and both can be evaluated over $0\le\psi\le\pi$. We evaluate the double integral numerically on a grid with a spacing of $3^\circ$ in both $\delta$ and $\psi$; reducing the spacing to $1^\circ$ changes $F_2$ by less than 1\%.

Without attenuation ($\tau\to0$), the integral reduces to the solid angle of the planetary disk, $2\pi(1-\cos\theta_{\mathrm{p}})$, giving
\begin{equation}
F_2 = 2\sigma T_\mathrm{p}^4 \left[1-\sqrt{1-\left(\frac{R_\mathrm{p}}{r}\right)^2}\right] \simeq \sigma T_\mathrm{p}^4 \left(\frac{R_\mathrm{p}}{r}\right)^2 \quad (r \gg R_\mathrm{p}).
\end{equation}

\section{Derivation of the temperature profile}
\label{sec:app_T}

Eliminating $T^4$ between equations~(\ref{eq:thermal_equilibrium}) and (\ref{eq:Jring}) gives
\begin{align}
\frac{d^2 J_{\mathrm ring}}{d\tau'^2} &= -\frac{3}{4\pi} \mathcal{H}(\tau'),\notag \\ 
\qquad \mathcal{H}(\tau') &\equiv (1-a_{\mathrm{r}})F_1\exp\left(-\frac{\tau'}{\mu_0}\right) + F_2(\tau'),
\label{eq:app_J}
\end{align}
where $\mathcal{H}(\tau')$ is the heating by the external radiation, i.e., the sum of the first two terms on the right-hand side of equation~(\ref{eq:thermal_equilibrium}). Since this equation and its boundary conditions are linear, the solution can be obtained by superposing the solutions for individual beams.
Consider a beam with flux $f$ that enters the ring from the illuminated side ($\tau'=0$) with direction cosine $\mu$ ($>0$) and contributes $f\exp(-\tau'/\mu)$ to $\mathcal{H}$. For the stellar beam, $f=(1-a_{\mathrm{r}})F_1$ and $\mu=\mu_0$; for the planetary radiation from the northern part of the disk, each direction $d\Omega$ is a beam with $f=(\sigma T_\mathrm{p}^4/\pi)\,d\Omega$. For a single beam, the general solution of equation~(\ref{eq:app_J}) is $J_{\mathrm ring}(\tau')=-(3f\mu^2/4\pi)\exp(-\tau'/\mu)+A\tau'+B$, where the constants $A$ and $B$ are fixed by the boundary conditions given below equation~(\ref{eq:Jring}). Inserting this solution into $\sigma T^4/\pi = \mathcal{H}/(4\pi) + J_{\mathrm ring}$, which follows from equation~(\ref{eq:thermal_equilibrium}), we find that the contribution of the beam to $\sigma T(\tau')^4$ is
\begin{equation}
\frac{f}{4}(1-3\mu^2)\exp\left(-\frac{\tau'}{\mu}\right) + c_1\tau' + c_2,
\label{eq:app_beam}
\end{equation}
where $c_1=\pi A$ and $c_2=\pi B$ are
\begin{align}
c_1 &= \frac{3}{3\tau+4}\,\frac{f}{4}\,\mu\left\{(3\mu-2)\exp\left(-\frac{\tau}{\mu}\right)-(3\mu+2)\right\}, \\
c_2 &= \frac{2}{3}c_1 + \frac{f}{4}\,\mu(3\mu+2).
\end{align}
For the stellar beam, these give the first term and the constants $C_1$ and $C_2$ in equation~(\ref{eq:T}).

The contribution of a beam entering from the unilluminated side ($\tau'=\tau$) with the same $f$ and $|\mu|$ is obtained by replacing $\tau'$ with $\tau-\tau'$ in Expression~(\ref{eq:app_beam}). Summing the contributions of such a symmetric pair of beams, the terms linear in $\tau'$ cancel, and we obtain
\begin{align}
\frac{f}{4}\left[\mu(3\mu+2) + \mu(3\mu-2)\exp\left(-\frac{\tau}{\mu}\right)\right.\notag\\
\left.+(1-3\mu^2)\left\{\exp\left(-\frac{\tau'}{\mu}\right)+\exp\left(-\frac{\tau-\tau'}{\mu}\right)\right\} \right].
\end{align}
Because the planetary disk is symmetric with respect to the ring plane, every direction in its northern part has a mirror counterpart in its southern part. Integrating this expression with $f=(\sigma T_\mathrm{p}^4/\pi)\,d\Omega$ over the northern part of the disk yields $Q_\mathrm{p}(\tau')$ in equation~(\ref{eq:Phi_p}).
As a check, in the optically thin limit ($\tau\to0$), equation~(\ref{eq:T}) reduces to $4\sigma T^4 = \mathcal{H}$, i.e., each particle is in equilibrium with the unattenuated external radiation alone, as expected.

\section{Significance of the two diagnostics}
\label{sec:app_S}

Our model light curves are noise-free. For each of them, we therefore define the significance as that obtained by a typical noisy observation, namely the median of the test statistic over the noisy realizations, which we evaluate analytically.

For the two-epoch diagnostic, the measured flux difference divided by $\sqrt{2}\sigma_d$ follows a normal distribution with unit variance and a mean whose absolute value is $S_{\mathrm{quad}}$. The median of its absolute value differs from $S_{\mathrm{quad}}$ by less than $10^{-3}$ for $S_{\mathrm{quad}}>2$, so we adopt equation~(\ref{eq:S_quad}) as the significance.

For the full-orbit diagnostic, if the planet is ringless, the $\chi^2$ of the ringless fit to noisy data follows a $\chi^2$ distribution with $\nu$ degrees of freedom. If the planet is ringed, it instead follows a noncentral $\chi^2$ distribution with $\nu$ degrees of freedom and noncentrality parameter $\chi^2_{\mathrm{min}}$, whose mean is $\nu+\chi^2_{\mathrm{min}}$; that is, observational noise adds, on average, $\nu$ to $\chi^2_{\mathrm{min}}$. Denoting the median of this distribution by $\tilde{\chi}^2$, we define $S_{\mathrm {LC}}$ as the Gaussian-equivalent significance of $\tilde{\chi}^2$ under the ringless hypothesis:
\begin{equation}
\mathrm{erfc}\left(\frac{S_{\mathrm {LC}}}{\sqrt{2}}\right) = Q_\nu\left(\tilde{\chi}^2\right),
\label{eq:S_LC}
\end{equation}
where $Q_\nu(x)$ is the probability that a $\chi^2$ variable with $\nu$ degrees of freedom exceeds $x$, and the left-hand side is the two-sided probability of a Gaussian deviation larger than $S_{\mathrm {LC}}\,\sigma$. For two epochs and a ringless model with a single free parameter (a constant flux; $\nu=1$), the best-fit model is the mean of the two fluxes, $\chi^2_{\mathrm{min}}=S_{\mathrm{quad}}^2$, and equation~(\ref{eq:S_LC}) reduces to equation~(\ref{eq:S_quad}).

With these definitions, the threshold $S=5$ has the same meaning for both diagnostics: a ringless planet exceeds it with a probability of $5.73\times10^{-7}$ (the two-sided probability of a $5\sigma$ Gaussian deviation), and a ringed planet exactly at the threshold exceeds it in 50\% of noisy realizations. For $n=10$, $S_{\mathrm {LC}}=5$ corresponds to $\chi^2_{\mathrm{min}}=36.95$ for scattered light ($\nu=8$) and $38.08$ for thermal emission ($\nu=9$). Since $\Delta F_{\mathrm{quad}}/\sigma_d$ and $\chi^2_{\mathrm{min}}$ scale as $\sigma_d^{-1}$ and $\sigma_d^{-2}$, respectively, results for other noise levels can be obtained from equations~(\ref{eq:S_quad}) and (\ref{eq:S_LC}).

\end{document}